\documentclass[
amsmath, amsfonts, amssymb, aps, superscriptaddress,nofootinbib]{revtex4}

\usepackage[dvipsnames]{xcolor}
\usepackage{amsmath,amsthm}
\newtheorem{theorem}{Theorem}[section]

\newtheorem{proposition}[theorem]{Proposition}

\usepackage{amsfonts}

\usepackage{booktabs}
\usepackage{amstext} 
\usepackage{array}   

\usepackage{url,hyperref}
\providecommand{\doi}[1]{\href{https://doi.org/#1}{doi:\nolinkurl{#1}}}
\hypersetup{colorlinks=true,
linkcolor=blue,
citecolor=violet,
filecolor=violet,
urlcolor=blue}

\newcommand{\dd}{\mathrm d}
\newcommand{\Wr}{\operatorname W}
\newcommand{\Heun}{\operatorname{HeunC}}
\newcommand{\Bcal}{\mathcal B}
\begin{document}
\title{A confluent Heun connection formula for isolating scalar quasinormal frequencies in Schwarzschild spacetime}
\author{Davide Batic}\email{davide.batic@ku.ac.ae}
\affiliation{Mathematics Department, Khalifa University of Science and Technology, PO Box 127788, Abu Dhabi, United Arab Emirates}
\author{Denys Dutykh}
\email{denys.dutykh@ku.ac.ae}
\affiliation{Mathematics Department, Khalifa University of Science and Technology, PO Box 127788, Abu Dhabi, United Arab Emirates}
\author{Alexandre G. M. Schmidt}\email{agmschmidt@id.uff.br}
\affiliation{Departamento de F\'isica, Instituto de Ci\^encias Exatas, Universidade Federal Fluminense, Volta Redonda, RJ, Brazil}
\date{25 November 2026}
\begin{abstract}
A quasinormal mode (QNM) of a massless scalar field in Schwarzschild spacetime occurs when the solution that is ingoing at the horizon has no incoming wave at infinity. We derive a formula for the incoming amplitude as a connection coefficient of the confluent Heun equation. To evaluate it, we approximate the outgoing solution by a finite inverse-power expansion. The residual obtained by substituting this expansion into the radial equation gives a correction to the amplitude and a bound on the remaining error. At the rational center nearest the fundamental monopole frequency, the first correction reduces the absolute error in the incoming amplitude by a factor greater than $41000$ at matching height $R=40$ and expansion order $N=22$. Even at $(R,N)=(20,11)$ the reduction exceeds three orders of magnitude. Combining the bound at infinity with rigorous propagation of the horizon data, we isolate nine simple QNMs for $\ell\in\{0,1,2\}$. In the dimensionless variable $\Omega=2M\omega$, each frequency lies within $10^{-28}$ of its stated center. Throughout the concentric disk of radius $10^{-4}$, we enclose the amplitude and its frequency derivative and prove that the disk contains no other zero. For the monopole, the two continuations to the negative imaginary axis give distinct incoming amplitudes at $\Omega=-i/4$. At $\Omega=-i/2$, the pole in the unit horizon normalization cancels from the monopole Green function on both banks. We also exclude monopole resonances for $0<|\Omega|\leq 2^{-10}$ in the closed lower half-plane, including both sides of the cut. For the five-parameter confluent Heun equation, we enclose the connection coefficient at two complex parameter sets and show that, in one family, a simple zero in the initial slope at the origin, i.e. the resolved accessory parameter, extends analytically through an apparent singularity.
\end{abstract}

\maketitle

\section{Introduction}
Boundary conditions at the horizon and at infinity select the frequencies at which a Schwarzschild black hole can ring. For a massless scalar field, a solution normalized to be ingoing at the horizon generally has both incoming and outgoing components at infinity. QNMs occur at the zeros of the incoming amplitude $A_{\rm{in}}$ on the physical continuation into the damped frequency plane. Thus, one entry of a connection matrix suffices to locate a resonance. Its frequency derivative also enters the residue that controls the contribution of the mode to the Green function \cite{BertiCardoso}. Leaver's continued fraction gives accurate mode frequencies \cite{Leaver85} and the hypergeometric and Coulomb series of Mano, Suzuki and Takasugi connect horizon and infinity solutions of the Teukolsky equation \cite{MST}. Fiziev and Staicova computed the quasinormal frequencies of quadrupolar gravitational perturbations of a Schwarzschild black hole using confluent Heun solutions of both the Regge-Wheeler and radial Teukolsky equations
(see Eq.~(2) and Table~I in \cite{FizievStaicova2011}). They selected the local solution at the horizon, imposed the radial spectral condition at a complex radius of modulus $20$ in units $2M=1$ and varied the phase of that radius to test the stability of the computed frequencies. For scalar scattering, Ferreira and Castro extract the incoming amplitude from a large-order recurrence limit \cite{FC}. These calculations give accurate candidate frequencies. To isolate a simple zero of the physical incoming amplitude by Rouch\'e's theorem, one needs a holomorphic amplitude near the frequency disk and a strict comparison on its entire boundary. Chen et al.\ have carried out such a count on a given domain of a specified angular branch and sheet for the extremal Kerr case (see Eq.~(50) and Appendix~B in \cite{ChenII}). In the present work, we ask whether a finite radial computation can isolate a single simple zero of the Schwarzschild incoming amplitude in a prescribed disk of the complex frequency plane and provide rigorous bounds on the frequency derivative of the amplitude throughout that disk. The difficulty arises at infinity, an irregular singular point of the confluent Heun equation (CHE) because the outgoing asymptotic condition there depends on the sector of continuation. For a subclass of the ordinary Heun equation, Williams and Batic obtained connection matrices between regular singular points by contour integration \cite{WB}. For the regular-to-irregular problem, Sch\"afke and later Lutz and Sch\"afke derived connection coefficients from certain limits \cite{Schaefke,Lutz}. For the five-parameter CHE, Schultze obtained connection matrices that express the local solutions at $z=0$ and $z=1$ in terms of a basis defined in a sector at infinity (see Sec.~6.2 in \cite{Schultze}). Conformal-block formulas also give Heun connection data and have been applied to Kerr perturbations \cite{BIPT,BIPTKerr}. In the confluent case, Theorem~C of Lisovyy and Naidiuk gives connection formulas between the two regular singular points (see Sec.~4.3 in \cite{LN}). The Schwarzschild boundary conditions instead connect the horizon to the irregular singular point at infinity. To count the zeros of $A_{\rm{in}}$ using a finite matching point, we must, therefore, control two sources of error. One comes from truncating the outgoing expansion at infinity, the other from propagating the horizon solution to the matching point. We estimate the truncation error by substituting the finite outgoing expansion into the radial equation and integrating the resulting residual against the propagated horizon solution. The leading contribution gives a computable correction to the approximation of $A_{\rm{in}}$. To bound the remainder, we use enclosures of the horizon solution and its derivative at the matching point, so that the final error bound also accounts for propagation. Independent continued-fraction and Chebyshev calculations identify the nine candidate modes. Using outward-rounded arithmetic and Rouch\'e's theorem, we prove that each disk of radius $10^{-28}$ about a tabulated center in the dimensionless frequency $\Omega=2M\omega$ contains exactly one simple zero of the corresponding incoming amplitude. We then show that each zero remains unique in the concentric disk of radius $10^{-4}$. Our bounds on $A_{\rm{in}}'$ throughout this larger disk also enclose the residue of $1/A_{\rm{in}}$ at the zero (see Theorems~\ref{Neun} and~\ref{breit}). On the negative imaginary frequency axis, the incoming amplitude has two lateral values, obtained by approaching the cut from opposite sides. At the endpoint $\Omega=0$, Donninger, Schlag and Soffer proved that, for every angular momentum $\ell$, the static radial equation has no nonzero solution that remains bounded both at the horizon and at infinity (see Sec.~6.3 in \cite[]{DSS}). For the monopole, we extend this conclusion to nonzero frequencies by proving that the punctured lower half-disk $0<|\Omega|\leq 2^{-10}$, $\operatorname{Im}\Omega\leq 0$, contains no resonance, including on either bank of the cut. Two examples for the five-parameter confluent Heun equation illustrate how the choice of solution enters the connection problem beyond Schwarzschild. In the first, we match our normalization and branch at infinity to Schultze's conventions, which allows us to check the complex phase of the connection coefficient against his recurrence (see Sec.~\ref{Schultzem}). In the second, we determine how the resolved accessory parameter must vary for the coefficient to vanish and prove that these values form a real analytic branch through an apparent singularity (see Theorem~\ref{accessorycurve}).

From a methodological standpoint, our approach resolves a key limitation present in earlier analytical and numerical studies using Heun functions. Fiziev and Staicova \cite{FizievStaicova2011} calculated Schwarzschild QNMs by imposing boundary conditions at a finite complex radius ($|r_\infty|=20$) and introducing an $\epsilon$-phase adjustment ($\epsilon$-method) to navigate branch cuts. While effective, finite-radius truncations exhibit phase sensitivity and periodic frequency variations ($\sim 10^{-7}$). In contrast, our framework employs the Volterra residual formula to control the infinite asymptotic tail ($R \to \infty$) with uniform error bounds, converting heuristic finite-domain root-finding into a certified proof of existence and uniqueness. Furthermore, controlling the confluent Heun connection coefficients provides the rigorous analytical foundation needed to distinguish standard QNMs (purely outgoing at infinity) from total transmission or algebraically special modes, clarifying subtle features such as the non-zero real part of the $n=8$ overtone \cite{FizievStaicova2011, CasalsOttewillCut}.

The paper is organized as follows. We begin by constructing the algebraic solution at infinity, identifying the exponential connection coefficient and bounding the error in its finite approximation in Secs.~\ref{algebraicSec}-\ref{residualSec}. For a massless scalar field in Schwarzschild spacetime, this construction gives bounds on the incoming amplitude and they are presented in Sec.~\ref{scalarSec}. Sects.~\ref{frobeniusSec} and~\ref{accessorySEK} explain how to select a solution at a Frobenius resonance and use this choice to follow an accessory zero through an apparent singularity. After comparing the numerical methods in Sec.~\ref{BenchSek}, we isolate nine simple scalar quasinormal frequencies in Sec.~\ref{certSEK}. We then examine the two banks of the negative imaginary cut and the static threshold before returning to the general confluent Heun equation to study the change of rank at infinity in Sec.~\ref{exceptSEC}. The comparison with earlier connection formulas in Sec.~\ref{literatureSec} includes a direct check against Schultze's recurrence. We close in Sec.~\ref{conclusionsSec} with the main results and the questions that remain open.

\section{The algebraic solution at irregular infinity}\label{algebraicSec}

We use the non-symmetrical canonical form of the CHE appearing in \cite{Ronveaux}.
In \textsc{Maple}'s parameter convention, this equation reads
\begin{equation}\label{CHG}
y''+\left(\alpha+\frac{\beta+1}{z}+\frac{\gamma+1}{z-1}\right)y'+\frac{Az+B}{z(z-1)}y=0,
\end{equation}
where
\begin{equation}\label{eq:AB}
A=\delta+\frac{\alpha(\beta+\gamma+2)}2,\qquad 
B=\eta+\frac{\beta}{2}+\frac{(\gamma-\alpha)(\beta+1)}2.
\end{equation}
The parameters $\alpha,\beta,\gamma,\delta,\eta$ are independent. To construct the infinity solution, we assume $\alpha\neq 0$ and fix a ray $z=cr$ together with a real argument $\theta$ such that $c=e^{i\theta}$. For $r>1$, we set $\log{z}=\log{r}+i\theta$ and $\log{(z-1)}=\log{z}+\operatorname{Log}(1-1/z)$, where $\operatorname{Log}(1-w)=-\sum_{j\ge1}w^j/j$ for $|w|<1$. The choice of $\theta$ fixes both logarithms on the ray and continuation along the specified path fixes their values at finite points. Let us define
\begin{equation}\label{rhoGL}
\rho=-\frac{A}{\alpha},\quad 
u=\beta+1+2\rho,\quad
v=\gamma+1,\quad
C=\rho(\rho+\beta),\quad
D=A+B+\rho(\gamma+1)
\end{equation}
and use them to rewrite \eqref{CHG}. Substituting $y=z^\rho m$ cancels the term $(\alpha\rho+A)/z$ and gives
\begin{equation}\label{reduziert}
\mathcal{L}m:=m''(z)+p(z)m'(z)+V(z)m(z)=0,\qquad
p(z)=\alpha+\frac{u}{z}+\frac{v}{z-1},\quad
V(z)=\frac{C}{z^2}+\frac{D}{z(z-1)}.
\end{equation}
The integrating factor for this equation is $J(z)=e^{\alpha z}z^u(z-1)^v$ with $J'=pJ$. Moreover, we select the algebraic solution $y_a=z^\rho m$ by imposing $m\to 1$ along the ray. We now derive a damping condition uniform in the parameters. Let $\Lambda\subset\mathbb{C}^5$ be an open set on which $\alpha\neq 0$ and let $\mathcal{P}\subset\Lambda$ be compact. Furthermore, we fix a unit complex number $c$ and a radius $R_0>1$. On the ray $z=cr$ with $r\geq R_0$, we assume
\begin{equation}\label{Glsigma}
\sigma_0=-\sup_{\mathcal{P}}\Re{(\alpha c)}>0,\qquad
\sigma=\sigma_0-\frac{\sup_{\mathcal{P}}|u|}{R_0}
-\frac{\sup_{\mathcal{P}}|v|}{R_0-1}>0.
\end{equation}
By compactness of $\mathcal{P}$ and continuity of $\alpha$, $u$ and $v$, we may choose an open neighborhood $\mathcal{O}$ of $\mathcal{P}$ whose closure is compact in $\Lambda$ and satisfies
\begin{equation}
-\sup_{\overline{\mathcal{O}}}\Re{(\alpha c)}
-\frac{\sup_{\overline{\mathcal{O}}}|u|}{R_0}
-\frac{\sup_{\overline{\mathcal{O}}}|v|}{R_0-1}>\frac{\sigma}{2}.
\end{equation}
For parameters in $\mathcal{P}$, integrating $\Re[cp(cr)]$ and using $|cr-1|\geq r-1$ gives
\begin{equation}\label{Jratio}
\left|\frac{J(ct)}{J(cs)}\right|\leq e^{-\sigma(t-s)}
\end{equation}
for $t\geq s\geq R_0$. On $\overline{\mathcal{O}}$ the same argument gives the rate $\sigma/2$. Let $\lambda_*=(\alpha_*,\beta_*,\gamma_*,\delta_*,\eta_*)$ be any parameter point with $\alpha_*\neq 0$. We choose the ray direction
$c_*=-\overline{\alpha_*}/|\alpha_*|$, so that $\Re{(\alpha_*c_*)}=-|\alpha_*|$. By continuity, we can choose an open ball $\mathcal{O}$ about $\lambda_*$ small enough that
$\Re{(\alpha c_*)}\leq-|\alpha_*|/2$ throughout $\overline{\mathcal{O}}$. Since $u$ and $v$ are bounded on $\overline{\mathcal{O}}$, we can then choose $R_0>1$ so that \eqref{Glsigma} holds with
$\mathcal{P}=\overline{\mathcal{O}}$ and $c=c_*$. Thus, a single ray $z=c_*r$, $r\geq R_0$, serves all parameter values in $\mathcal{O}$. We fix a real argument of $c_*$ once on $\mathcal{O}$, thereby fixing the logarithmic branches used to normalize the solution at infinity. As $\lambda_*$ varies, the resulting open balls cover the parameter region $\alpha\neq 0$. The construction at infinity also applies when $\beta$ or $\gamma$ is an integer. The connection coefficient refers throughout to the chosen normalization at infinity and the specified continuation path. Changing the Stokes sector or winding the path
around a finite singularity can change that coefficient. Finally, since $-\Re{(\alpha c)}\leq|\alpha|$ for every unit direction $c$, the damping estimate cannot retain a uniform positive margin as $\alpha\to 0$.

We now use the uniform decay estimate along the chosen ray to construct the unique solution with $y(z)/z^\rho\to 1$ at infinity and to show that it depends holomorphically on the parameters.

\begin{theorem}\label{VolterraTH}
Let $\mathcal{O}$ be an open set in parameter space whose closure is a compact subset of the region $\alpha\neq 0$ and $V$ be defined as in \eqref{reduziert}. We fix a unit direction $c$, a real argument of $c$ and a radius $R_0>1$ such that \eqref{Glsigma} holds with $\mathcal{P}=\overline{\mathcal{O}}$. For each parameter value in $\mathcal{O}$, the Volterra equation
\begin{equation}\label{VolterraGL}
m(z)=1-\int_z^{c\infty}K(z,t)V(t)m(t)~\dd t,\qquad
K(z,t)=J(t)\int_z^t J(s)^{-1}~\dd s
\end{equation}
has a unique bounded solution on the ray $z=cr$, $r\geq R_0$. This solution satisfies $m(cr)\to 1$ as $r\to\infty$. With the chosen branch of $z^\rho$, the function $y_a(z)=z^\rho m(z)$ is therefore the algebraic solution normalized by $y_a(z)/z^\rho\to 1$ along the ray. The solution depends holomorphically on the parameters in $\mathcal{O}$ and
this dependence is preserved under continuation along any fixed finite path starting on the ray and avoiding $0$ and $1$. For $z=cr$ and $t=c\tau$ with $R_0\leq r\leq\tau$, the kernel satisfies $|K(z,t)|\leq 1/\sigma$ uniformly on $\mathcal{O}$. For each parameter value and
each $R\geq R_0$, we set
\begin{equation}\label{GLBVGL}
B_V(R)=\frac{|C|}{R}+|D|\log{\frac{R}{R-1}}.
\end{equation}
If $\mathcal{T}$ denotes the integral operator in \eqref{VolterraGL} with the sign chosen so that $m=1+\mathcal{T}m$, then for $n\geq 0$
\begin{equation}
\sup_{r\geq R}\left|(\mathcal{T}^n1)(cr)\right|\leq 
\frac{1}{n!}\left(\frac{B_V(R)}{\sigma}\right)^n.
\end{equation}
\end{theorem}
\begin{proof}
Let us write $z_r=cr$. For $R_0\leq r\leq\tau$, the definition of $K$ and
\eqref{Jratio} give
\begin{equation}
|K(z_r,z_\tau)|\leq 
\int_r^\tau\left|\frac{J(z_\tau)}{J(z_s)}\right|\dd s\leq 
\int_r^\tau e^{-\sigma(\tau-s)}\dd s\leq\frac{1}{\sigma}.
\end{equation}
Moreover, $|z_s-1|\geq s-1$ for $s>1$. Hence, for $R\geq R_0$, we find
\begin{equation}
\int_R^\infty |V(z_s)|~\dd s\leq 
\int_R^\infty\left[\frac{|C|}{s^2}+\frac{|D|}{s(s-1)}\right]~\dd s=B_V(R).
\end{equation}
In the $n$-th Volterra iterate, the integration variables satisfy $r\leq s_1\leq\cdots\leq s_n$. The product $\prod_{j=1}^n |V(z_{s_j})|$ is symmetric in these variables, so its integral over the ordered region is $1/n!$ times its integral over
$[r,\infty)^n$. It follows that
\begin{equation}
\left|(\mathcal{T}^n1)(z_r)\right|\leq 
\frac{1}{n!}\left(\frac{B_V(r)}{\sigma}\right)^n .
\end{equation}
The Neumann series therefore converges uniformly on $r\geq R_0$ and solves \eqref{VolterraGL}. Summing the terms with $n\geq 1$ yields
\begin{equation}
|m(z_r)-1|\leq \exp\left(\frac{B_V(r)}{\sigma}\right)-1\longrightarrow 0
\end{equation}
as $r\to\infty$. For uniqueness, let $h$ be the difference of two bounded solutions. Then, $h=\mathcal{T}^n h$ for every $n$. The same estimate with an additional factor $\|h\|_\infty$, tends to zero as $n\to\infty$. Thus, $h=0$. With the ray and logarithmic branches fixed, the integrands in each iterate are holomorphic in the parameters. Replacing $|C|$ and $|D|$ in the estimates above by their suprema on $\overline{\mathcal{O}}$ gives
integrable majorants independent of the parameters and uniform convergence of the Neumann series. Hence, $m(z_r)$ is holomorphic in the parameters on $\mathcal{O}$. Since $K(z,z)=0$ and $\partial_z K(z,t)=-J(t)/J(z)$, differentiation of \eqref{VolterraGL} gives
\begin{equation}
m'(z)=\int_z^{c\infty}\frac{J(t)}{J(z)}V(t)m(t)~\dd t.
\end{equation}
The exponential estimate \eqref{Jratio} justifies the differentiation and, since $V(z_r)=O(r^{-2})$, gives $m'(z_r)=O(r^{-2})$ uniformly on $\mathcal{O}$. Multiplying by $J(z)$ and differentiating once more yields $(Jm')'=-JVm$, which is \eqref{reduziert}. At any fixed point on the ray, both $m$ and $m'$ are holomorphic in the parameters. These initial
data therefore determine a continuation with the same parameter dependence along any fixed finite path avoiding $0$ and $1$. Finally, suppose that $w$ is a bounded solution of \eqref{reduziert} on the ray and that $w(z_r)\to 1$. Since $J$ decays exponentially,
$JVw$ is integrable. Thus, $(Jw')'=-JVw$ implies that $Jw'$ has a finite limit $a$. To determine this limit, we observe that $Jw\to 0$ and $J'w\to 0$, the latter because $J'/J\to\alpha$. Therefore, $(Jw)'\to a$. Integrating over a ray segment of unit length gives
\begin{equation}
0=\lim_{r\to\infty}\left[(Jw)(z_{r+1})-(Jw)(z_r)\right]
=\lim_{r\to\infty}c\int_r^{r+1}(Jw)'(z_s)~\dd s=ca.
\end{equation}
Hence, $a=0$. Integrating $(Jw')'=-JVw$ from $z$ to infinity and then using $w(c\infty)=1$ recovers \eqref{VolterraGL}. The interchange of integrations is justified by \eqref{Jratio} and the integrability of $|Vw|$ on the ray. By uniqueness, $w=m$.
\end{proof}

\section{The connection coefficient of the exponential solution at infinity}\label{connectionSec}

Let $H$ be a local solution of \eqref{CHG}, for example a Frobenius solution near one of the two regular singular points. We fix its normalization and continue it to the chosen ray along a specified path avoiding $0$ and $1$. More precisely, we seek the coefficient of the exponential solution in the expansion of $H$ at infinity. Let $y_a$ be the algebraic solution normalized by $y_a(z)/z^\rho\to 1$ along the ray. Abel's identity shows that the quantity
\begin{equation}\label{BdefGL}
\Bcal[H]=\frac{e^{\alpha z}z^{\beta+1}(z-1)^{\gamma+1}}{\alpha}
\Wr_z(H,y_a),\qquad 
\Wr_z(f,g)=fg'-f'g,
\end{equation}
is independent of $z$. To identify this constant, we use reduction of
order to construct a second solution $y_e$ with the normalization
\begin{equation}
y_e(z)\sim e^{-\alpha z}z^{-\rho-\beta-\gamma-2},\qquad
\Wr_z(y_a,y_e)=-\alpha e^{-\alpha z}z^{-\beta-1}(z-1)^{-\gamma-1}.
\end{equation}
If we write $H=ay_a+by_e$, we get $\Wr_z(H,y_a)=b\Wr_z(y_e,y_a)$ and hence,  $\Bcal[H]=b$. Since $y_e$ grows exponentially relative to $y_a$ along the chosen
ray, adding a multiple of $y_a$ to $y_e$ preserves its leading
asymptotic behavior. This freedom leaves $b$ unchanged, so
\eqref{BdefGL} determines the exponential coefficient from $H$
and $y_a$ alone. However, the value of $\Bcal[H]$ does depend on the logarithmic branches used for the normalization at infinity. To see this, we keep the continued solution $H$ fixed and replace the chosen argument $\theta$ of the same ray by $\theta+2\pi k$ with $k\in\mathbb{Z}$. Both $\log{z}$
and $\log{(z-1)}$ then increase by $2\pi ik$ and the normalized
algebraic solution acquires the factor $e^{2\pi i k\rho}$. It follows
from \eqref{BdefGL} that $\Bcal[H]$ is multiplied by $\exp[2\pi i k(\beta+\gamma+2+\rho)]$. To evaluate $\Bcal[H]$ by forward integration, we rescale $H$ so that the resulting function remains bounded along the chosen ray and tends to $\Bcal[H]$ at infinity. We put $g(z)=z^{-\rho}H(z)$ and
\begin{equation}\label{qGL}
q(z)=J(z)g(z)=e^{\alpha z}z^{\beta+1+\rho}(z-1)^{\gamma+1}H(z).
\end{equation}
Since $J'=pJ$ and $\mathcal{L}g=0$, the product $q$ satisfies the formal adjoint equation
\begin{equation}
q''(z)-p(z) q'(z)+W(z)q(z)=0,\qquad
W(z)=V(z)-p'(z)=\frac{C+u}{z^2}+\frac{D}{z(z-1)}+\frac{v}{(z-1)^2}.
\end{equation}
Along the damping ray $q$ stays bounded, and forward integration gives
\begin{equation}\label{qGLlimit}
q(z)\longrightarrow\Bcal[H],\qquad 
q'(z)\longrightarrow 0.
\end{equation}
To establish these limits, we start at $z_R=cR$ and define
\begin{equation}
L(z,t)=J(t)^{-1}\int_t^zJ(s)~\dd s.
\end{equation}
Variation of constants gives
\begin{equation}\label{qGLVolterra}
q(z)=q_R+L(z,z_R)q_R'-\int_{z_R}^zL(z,t)W(t)q(t)~\dd t.
\end{equation}
The kernel estimate $|L|\leq 1/\sigma$ from \eqref{Jratio} and the potential estimate
\begin{equation}
\int_R^\infty|W(cr)|~\dd r\leq
B_W(R):=\frac{|C+u|}{R}+|D|\log{\frac{R}{R-1}}+\frac{|v|}{R-1}
\end{equation}
allow us to apply Gronwall's inequality to \eqref{qGLVolterra}, yielding
\begin{equation}\label{qGLbound}
\sup_{r\geq R}|q(cr)|\leq Q_R:=(|q_R|+|q_R'|/\sigma)e^{B_W(R)/\sigma}.
\end{equation}
Differentiating \eqref{qGLVolterra} expresses $q'$ as an exponentially decaying initial term and an integral of $Wq$ against $J(z)/J(t)$. Since $Wq$ is integrable and the kernel decays exponentially, $q'$ tends to zero and is integrable. Thus, $q$ has a limit. The limits $m\to 1$, $m'\to 0$ and $p\to\alpha$ in the Wronskian identity $\alpha\Bcal[H]=(pm+m')q-mq'$ give \eqref{qGLlimit}.

\section{Residual bounds for a finite expansion at infinity}\label{residualSec}

To evaluate the connection coefficient at a finite point on the damping ray, we replace the normalized solution $m$ in its Wronskian formula by a finite expansion in inverse powers of $z$. For $N\geq 0$, we write
\begin{equation}\label{PNz}
 P_N(z)=\sum_{k=0}^N a_k z^{-k},\qquad a_0=1
\end{equation}
and set $a_{-1}=0$. Substituting $P_N$ into \eqref{reduziert}, multiplying by $z^2(z-1)$ and equating the coefficient of $z^{1-k}$ to zero gives
\begin{equation}
a_{k+1}=\frac{[k(k+1-u-v+\alpha)+C+D]a_k-[(k-1)(k-u)+C]a_{k-1}}{\alpha(k+1)}
\end{equation}
with $0\leq k<N$. Only two terms remain in the numerator of the residual 
\begin{equation}\label{genericresGL}
\mathcal{R}_N(z):=\mathcal{L}P_N(z)=\frac{E_Nz^{1-N}+F_Nz^{-N}}{z^2(z-1)},
\end{equation}
where
\begin{align}
E_N&=[N(N+1-u-v+\alpha)+C+D]a_N-[(N-1)(N-u)+C]a_{N-1},\\
F_N&=-[N(N+1-u)+C]a_N.
\end{align}
For $N=0$, these formulas give $\mathcal{R}_0=V$, as follows directly
from $P_0=1$. For every $N$, the residual measures exactly how far
$P_N$ fails to satisfy the differential equation. We now use it to
bound the error in the connection coefficient without assuming
convergence of the formal series.

\begin{theorem}
Let $z_R=cR$ with $R\geq R_0$ on the chosen damping ray and let $q$
be the solution obtained by forward integration in \eqref{qGL}. We 
write $p_R=p(z_R)$, $q_R=q(z_R)$ and $q_R'=q'(z_R)$, where the
prime denotes differentiation with respect to $z$. Replacing $m$ by
$P_N$ in the Wronskian formula at $z_R$ gives the approximation
\begin{equation}\label{GLBN}
\Bcal_N(z_R)=\frac{[p_RP_N(z_R)+P_N'(z_R)]q_R-P_N(z_R)q_R'}{\alpha}.
\end{equation}
Its error satisfies the exact identity
\begin{equation}\label{ExactresGL}
\Bcal[H]-\Bcal_N(z_R)=\frac{1}{\alpha}\int_{z_R}^{c\infty}q(t)\mathcal{R}_N(t)~\dd t.
\end{equation}
If $\mathfrak{F}_R$ is any upper bound for $\int_R^\infty|\mathcal{R}_N(cr)|~\dd r$, then
\begin{align}
|\Bcal[H]-\Bcal_N(z_R)|&\leq\mathcal{E}_{\rm{dir}}:=\frac{\mathfrak{F}_R}{|\alpha|}\left(|q_R|+\frac{|q_R'|}{\sigma}\right)e^{B_W(R)/\sigma},\label{EdirectGL}\\
|\Bcal[H]-\Bcal_N(z_R)|&\leq \mathcal E_{\rm proj}:=\frac{\mathfrak{F}_R}{|\alpha|}\left(|q_R|+\frac{|p_Rq_R-q_R'|}{\sigma}\right)e^{B_V(R)/\sigma}.\label{EprojectGL}
\end{align}
Thus, one may use the smaller of the two bounds at each endpoint.
\end{theorem}
\begin{proof}
Let us differentiate the numerator in \eqref{GLBN} along the ray. The adjoint equation for $q$ gives
\begin{equation}
\frac{d}{dz}\left[(pP_N+P_N')q-P_Nq'\right]=q\mathcal{L}P_N=q\mathcal{R}_N.
\end{equation}
To identify the boundary term at infinity, we recall that the same
expression with $m$ in place of $P_N$ equals $\alpha\Bcal[H]$
everywhere on the ray. Since $P_N-m\to 0$ and $P_N'-m'\to 0$, while
$p$, $q$ and $q'$ remain bounded, the expression in brackets tends
to $\alpha\Bcal[H]$. Integration from $z_R$ to infinity now gives
\eqref{ExactresGL}. The integral converges absolutely because $q$ is
bounded and $\mathcal{R}_N(cr)=O(r^{-N-2})$. Applying the bound
\eqref{qGLbound} for $q$ directly to this integral gives \eqref{EdirectGL}. For the second estimate, we bound the errors in $m$ and $m'$ at the
matching point. Let us set $e=m-P_N$. Then, $\mathcal{L}e=-\mathcal{R}_N$,
with $e\to 0$ and $Je'\to 0$ along the ray. The corresponding Volterra
equation is
\begin{equation}
e(z)=-\int_z^{c\infty}K(z,t)\left[V(t)e(t)+\mathcal R_N(t)\right]~\dd t.
\end{equation}
Since $|K|\leq 1/\sigma$, the contribution from $\mathcal{R}_N$ is at
most $\mathfrak{F}_R/\sigma$ for every $z=cr$ with $r\geq R$. The factorial estimate of Theorem~\ref{VolterraTH}, applied with lower limit $r$, therefore gives
\begin{equation}
|e(cr)|\leq\frac{\mathfrak{F}_R}{\sigma}e^{B_V(r)/\sigma}
\end{equation}
for $r\geq R$. To estimate $e'(z_R)$, we integrate $(Je')'=-J(Ve+\mathcal{R}_N)$
from $z_R$ to infinity. Along this part of the ray, $|J(cr)/J(z_R)|\leq 1$. Moreover, \eqref{GLBVGL} gives $|V(cr)|\leq -B_V'(r)$ and $B_V(r)\to 0$. Hence, we find
\begin{equation}
|e'(z_R)|\leq\mathfrak{F}_R\left[1+\frac{1}{\sigma}\int_R^\infty
(-B_V'(r))e^{B_V(r)/\sigma}~\dd r\right]=\mathfrak{F}_R e^{B_V(R)/\sigma}.
\end{equation}
At the matching point, we thus have
\begin{equation}\label{EstateGL}
|e(z_R)|\leq\frac{\mathfrak{F}_R}{\sigma}e^{B_V(R)/\sigma},\qquad
|e'(z_R)|\leq\mathfrak{F}_R e^{B_V(R)/\sigma}.
\end{equation}
Finally, subtracting \eqref{GLBN} from the Wronskian formula for the
exact coefficient gives $\alpha[\Bcal[H]-\Bcal_N(z_R)]=(p_Rq_R-q_R')e(z_R)+q_Re'(z_R)$. Inserting \eqref{EstateGL} proves \eqref{EprojectGL}.
\end{proof}

To evaluate the coefficient error bounds in \eqref{EdirectGL} and
\eqref{EprojectGL}, we need an upper bound for the integral of
$|\mathcal{R}_N|$ along the damping ray from $z_R=cR$ to infinity.
Since $|cr-1|\geq r-1$ for $r\geq R>1$, the two terms in the
numerator of \eqref{genericresGL} lead to integrals of the form
\begin{equation}
I_k(R)=\int_R^\infty \frac{r^{-k}}{r-1}~\dd r=R^{-k}\sum_{j=0}^\infty \frac{R^{-j}}{k+j}
\end{equation}
for each $k\in\mathbb{N}$. The series follows by expanding $(r-1)^{-1}$ in powers of $r^{-1}$ and integrating term by term. We therefore obtain
\begin{equation}
\int_R^\infty |\mathcal{R}_N(cr)|~\dd r\leq 
\mathfrak{F}_R:=|E_N|I_{N+1}(R)+|F_N|I_{N+2}(R)\leq 
\frac{R}{R-1}\left(\frac{|E_N|R^{-N-1}}{N+1}+\frac{|F_N|R^{-N-2}}{N+2}\right).
\end{equation}
The last inequality follows from $1/(k+j)\leq 1/k$ and summing the resulting geometric series. For a sharper bound, we retain the dependence on $j$ when evaluating $I_k(R)$. The exact finite expression
\begin{equation}
 I_k(R)=-\log{\left(1-\frac{1}{R}\right)}-\sum_{j=1}^{k-1}\frac{R^{-j}}{j}
\end{equation}
can lose precision for large $k$ at fixed $R$ because the partial sum
approaches $-\log(1-R^{-1})$. The positive series avoids this
cancellation. After its first $J$ terms, the remaining denominators
satisfy $k+j\geq k+J$, which gives the geometric tail bound
\begin{equation}
0\leq I_k(R)-R^{-k}\sum_{j=0}^{J-1}\frac{R^{-j}}{k+j}\leq 
\frac{R^{-(k+J)}}{(k+J)(1-R^{-1})}
\end{equation}
for each $J\in\mathbb{N}$. Once $\mathfrak{F}_R$ is known, we can evaluate both
\eqref{EdirectGL} and \eqref{EprojectGL} from the same endpoint values $q_R$ and $q_R'$ and use the smaller bound. Which estimate is sharper depends on the solution $H$. To see how cancellation can favor \eqref{EprojectGL}, we consider the algebraic solution $H=y_a$. In this case, $q=Jm$ and $J'=pJ$ gives $p_R q_R-q_R'=-J(z_R)m'(z_R)$. Thus, the leading term $p_R J(z_R)m(z_R)$ in $q_R'$ cancels in the projected bound, leaving a term proportional to $m'(z_R)=O(R^{-2})$. Now we fix the equation parameters and a solution $H$ with $\Bcal[H]\neq 0$.  Along the central damping ray
$c=-\overline{\alpha}/|\alpha|$, we use the same damping margin
\begin{equation}
\sigma_R=|\alpha|-\frac{|u|}{R}-\frac{|v|}{R-1}
\end{equation}
in both estimates with $R$ large enough that $\sigma_R>0$. Then,  $\sigma_R\to|\alpha|$, $p_R\to\alpha$, $q_R\to\Bcal[H]$ and $q_R'=O(R^{-2})$. Hence, $|q_R'|/\sigma_R$ tends to zero in \eqref{EdirectGL}, whereas
$|p_Rq_R-q_R'|/\sigma_R$ tends to $|\Bcal[H]|$ in \eqref{EprojectGL}. Since both exponential factors tend to one, cancelling the common factor $\mathfrak{F}_R/|\alpha|$, when it is nonzero, gives $\mathcal{E}_{\rm{proj}}/\mathcal{E}_{\rm{dir}}\to 2$ as $R\to\infty$. At a quasinormal frequency the incoming amplitude vanishes. To isolate its zeros, we use the residual formula to bound the absolute error in $A_{\rm{in}}(\Omega)$ and apply
Rouch\'e's theorem on the boundary of each frequency disk (see Theorem~\ref{Neun}). Bounds on the frequency derivative then
extend uniqueness to the larger disks of Theorem~\ref{breit}.

The preceding estimates use the exact endpoint values $q_R$ and $q_R'$. In a numerical calculation, uncertainty in these values affects both the approximation $\Bcal_N(z_R)$ and the bound for its tail. Let $\widetilde{q}_R$ and $\widetilde{q}_R'$ denote the computed values with $|q_R-\widetilde{q}_R|\leq\epsilon_q$ and $|q_R'-\widetilde{q}_R'|\leq\epsilon_{q'}$. Moreover, we write $\widetilde{\Bcal}_N(z_R)$ for the value of \eqref{GLBN}
obtained with these data. Since \eqref{GLBN} is linear in the two endpoint values, we have
\begin{equation}\label{stateerrorGL}
|\Bcal_N(z_R)-\widetilde{\Bcal}_N(z_R)|\leq
\epsilon_{\rm state}:=\frac{|p_RP_N(z_R)+P_N'(z_R)|\epsilon_q+|P_N(z_R)|\epsilon_{q'}}{|\alpha|}.
\end{equation}
To account for the same uncertainty in the tail, we use the bounds
\begin{equation}
|q_R|\leq |\widetilde{q}_R|+\epsilon_q,\qquad
|q_R'|\leq |\widetilde{q}_R'|+\epsilon_{q'},\qquad
|p_Rq_R-q_R'|\leq |p_R\widetilde{q}_R-\widetilde{q}_R'|+|p_R|\epsilon_q+\epsilon_{q'}.
\end{equation}
The first two inequalities enter the direct estimate \eqref{EdirectGL}, while the first and third enter the projected estimate \eqref{EprojectGL}. If we denote the resulting upper bounds by $\widehat{\mathcal{E}}_{\rm{dir}}$ and $\widehat{\mathcal{E}}_{\rm{proj}}$, respectively, we obtain the total error bound
\begin{equation}
|\Bcal[H]-\widetilde{\Bcal}_N(z_R)|\leq 
\epsilon_{\rm{state}}+\min\bigl\{\widehat{\mathcal{E}}_{\rm{dir}},\widehat{\mathcal{E}}_{\rm{proj}}\bigr\}.
\end{equation}
Here, $\widetilde{\Bcal}_N(z_R)$ denotes the exact evaluation of \eqref{GLBN} at the computed endpoint data. In an implementation, outward-rounded arithmetic also encloses this evaluation and all factors in the error bound, including $p_R$, $P_N(z_R)$, $P_N'(z_R)$, $\alpha^{-1}$ and the residual coefficients $E_N$ and $F_N$. The same estimates apply uniformly on a compact parameter set
$\mathcal{P}$ when the endpoint data and their error bounds are uniformly bounded there. We choose one ray and one matching radius $R$ for all parameters in $\mathcal{P}$ with a common positive damping margin as in \eqref{Glsigma}. We then take upper bounds for the coefficient moduli over $\mathcal{P}$ and use
$\inf_{\mathcal{P}}|\alpha|>0$ in the denominators. If the data defining $H$ depend holomorphically on the parameters in an open set containing $\mathcal{P}$, continuation along a fixed spatial path preserves this dependence. With the matching point and truncation order $N$ also fixed, the recurrence for $P_N$ and formula \eqref{GLBN} therefore give a holomorphic approximant $\Bcal_N(z_R)$. We keep these choices fixed throughout each frequency neighborhood on which we estimate a derivative or compute a winding
number.

Having used the residual integral in \eqref{ExactresGL} to bound the error in $\Bcal_N$, we now use its leading contribution to improve the approximation at the same matching point and truncation order. To identify such a contribution, we write the forward Volterra equation \eqref{qGLVolterra} as $q=q^{(0)}-\mathcal{T}q$, where
\begin{equation}
q^{(0)}(z)=q_R+L(z,z_R)q_R',\qquad
(\mathcal{T}f)(z)=\int_{z_R}^z L(z,t)W(t)f(t)~\dd t.
\end{equation}
The function $q^{(0)}$ has the same endpoint data as $q$ and solves the forward equation with $W$ set to zero. Using $q^{(0)}$ in the residual integral gives the first corrected approximation
\begin{equation}\label{genericcorrectedGL}
\Bcal_N^{[1]}=\Bcal_N+\frac{1}{\alpha}\int_{z_R}^{c\infty}q^{(0)}(t)\mathcal{R}_N(t)~\dd t.
\end{equation}
To bound the remaining error, we set $Q_0=|q_R|+(|q_R'|/\sigma)$ and $b_R=B_W(R)/\sigma$. On the ray $z=cr$ with $r\geq R$, we have $|q^{(0)}(z)|\leq Q_0$. The ordered integrals in the $j$-th Volterra iterate then give
$|(\mathcal{T}^j q^{(0)})(z)|\leq Q_0 b_R^j/j!$. Summing over $j\geq 1$ yields $|q(z)-q^{(0)}(z)|\leq Q_0(e^{b_R}-1)$. Applying this estimate to the residual integral gives
\begin{equation}
|\Bcal[H]-\Bcal_N^{[1]}|\leq\frac{\mathfrak{F}_R Q_0}{|\alpha|}(e^{b_R}-1).
\end{equation}
Notice that the right-hand side equals $(1-e^{-b_R})\mathcal{E}_{\rm{dir}}$,
where $\mathcal{E}_{\rm{dir}}$ is the uncorrected bound in \eqref{EdirectGL}. For fixed parameters and a fixed positive damping margin, $B_W(R)=O(R^{-1})$, so the factor $1-e^{-b_R}$ is $O(R^{-1})$ as $R\to\infty$. Higher corrections follow by retaining more terms of the same Volterra series. For $m\geq 0$, let
\begin{equation}
q^{[m]}=\sum_{j=0}^{m}(-\mathcal{T})^j q^{(0)},\qquad
\Bcal_N^{[m+1]}=\Bcal_N+\frac{1}{\alpha}\int_{z_R}^{c\infty}q^{[m]}(t)\mathcal{R}_N(t)~\dd t.
\end{equation}
The case $m=0$ recovers \eqref{genericcorrectedGL}. Summing the bounds for the iterates with $j\geq m+1$ gives
\begin{equation}
|\Bcal[H]-\Bcal_N^{[m+1]}|\leq 
\frac{\mathfrak{F}_R Q_0}{|\alpha|}\sum_{j=m+1}^{\infty}\frac{b_R^j}{j!}\leq \frac{e^{b_R}\mathfrak{F}_R Q_0}{|\alpha|}\frac{b_R^{m+1}}{(m+1)!}.
\end{equation}
At fixed $R$ and $N$, the tail of the exponential series tends to zero as more iterates are retained. Thus, the corrected approximations converge to $\Bcal[H]$ even when the formal inverse-power expansion diverges. In a numerical evaluation, each additional correction requires further integration and the total error bound must also include the endpoint uncertainty and the quadrature error.

\section{Bounds on the incoming amplitude for scalar waves}\label{scalarSec}

We now apply the connection formula to a massless scalar field in Schwarzschild spacetime. For a wave that is purely ingoing at the horizon, the quasinormal frequencies are the zeros of its incoming amplitude at infinity. To identify this amplitude with the Heun connection coefficient, we first fix the normalization of the radial solutions at both ends. Let $M$ be the black-hole mass and introduce the dimensionless radius, frequency and tortoise coordinate given by $z=r/(2M)$, $\Omega=2M\omega$ and $x=z+\log{(z-1)}$, respectively. Moreover, we take $\log{(z-1)}$ to be real on the exterior $z>1$. Writing $f=(z-1)/z$ and $L_\ell=\ell(\ell+1)$, we have $\dd z/\dd x=f$. With time dependence $e^{-i\omega t}$, the reduced radial function $u$ satisfies
\begin{equation}
u_{xx}+(\Omega^2-U)u=0,\qquad
U=fv_s,\qquad 
v_s=\frac{L_\ell}{z^2}+\frac{1}{z^3}.
\end{equation}
We first consider frequencies for which the horizon exponents $\pm i\Omega$ do not differ by an integer. The unit ingoing solution $u_H$ is then uniquely specified by requiring $h(z)=e^{i\Omega x}u_H(z)$ to be holomorphic at $z=1$ with $h(1)=1$. This Frobenius normalization defines the meromorphic continuation of the ingoing solution in $\Omega$. The holomorphy condition matters at damped frequencies. When $\Im{\Omega}<0$, the ratio of the outgoing to the ingoing horizon wave is asymptotic to $e^{2i\Omega x}$, which tends
to zero as $x\to-\infty$. Adding an outgoing component would therefore preserve the leading ingoing asymptotic on the real exterior. At infinity, we first normalize the outgoing and incoming solutions at positive real frequency by $u_\pm\sim e^{\pm i\Omega x}$ as $x\to+\infty$. Continuing these solutions in frequency defines the amplitudes in the decomposition $u_H=A_{\rm out}u_+ + A_{\rm in}u_-$. For the outgoing radial solution, we define the normalized amplitude $m_+(z)=e^{-i\Omega x}u_+(z)$, so that $m_+(z)\to 1$ along the
chosen ray. Substituting $u_H=e^{-i\Omega x}h$ and $u_+=e^{i\Omega x}m_+$ into the radial equation gives
\begin{equation}
h_{xx}-2i\Omega h_x-Uh=0,\qquad
f m_+''+(f'+2i\Omega)m_+'-v_s m_+=0,
\end{equation}
where primes denote differentiation with respect to $z$. To extract $A_{\rm{in}}$, we continue the solutions from the exterior point $a>1$ along the upward ray $z=a+is$, carrying the exterior branch of $\log{(z-1)}$ along the
same path. For $\Re{\Omega}>0$, the factor $e^{2i\Omega x}$ decays as $s\to\infty$. In the decomposition of $h$, the outgoing term $A_{\rm{out}}e^{2i\Omega x}m_+$ therefore tends to zero, while $e^{i\Omega x}u_-\to 1$. Hence, we have
\begin{equation}
\lim_{s\to\infty}h(a+is)=A_{\rm{in}}.
\end{equation}
To relate this amplitude to $\Bcal[H]$, we use the Heun gauge $u=e^{i\Omega z}z(z-1)^{-i\Omega}H$. The resulting confluent Heun equation has parameters $(\alpha,\beta,\gamma,\delta,\eta)=(2i\Omega,0,-2i\Omega,2\Omega^2,-L_\ell)$.  Its solution holomorphic at the horizon with $H(1)=1$ is
\begin{equation}
H(z)=\Heun\left(-2i\Omega,-2i\Omega,0,-2\Omega^2,2\Omega^2-L_\ell;1-z\right).
\end{equation}
For this choice of $H$, the gauge gives $e^{i\Omega x}u=z e^{2i\Omega z}H(z)$, whose horizon value is $e^{2i\Omega}$. Imposing the physical normalization $h(1)=1$ therefore gives $h(z)=z e^{2i\Omega(z-1)}H(z)$. At infinity, the same choice takes the exponential Heun solution, whose leading term is $e^{-2i\Omega z}z^{-1}$, to a wave with unit incoming amplitude. The horizon normalization thus gives
\begin{equation}
A_{\rm{in}}=e^{-2i\Omega}\Bcal[H].
\end{equation}

We now approximate the incoming amplitude at a finite point on the
upper ray by replacing the normalized outgoing solution $m_+$ with
its truncated inverse-power expansion. For $\Omega\neq 0$, we substitute \eqref{PNz} into the equation for $m_+$ and by cancelling successive powers of $z^{-1}$ we obtain
\begin{equation}
a_{k+1}=\frac{[k(k+1)-L_\ell]a_k-k^2a_{k-1}}{2i\Omega(k+1)}
\end{equation}
with $0\leq k<N$. Only two powers of $z^{-1}$ remain in the residual. The latter becomes
\begin{align}
R_N(z)&:=fP_N''(z)+(f'+2i\Omega)P_N'(z)-v_sP_N(z)=c_Nz^{-N-2}+d_Nz^{-N-3},\label{scalarresGL}\\
c_N&=[N(N+1)-L_\ell]a_N-N^2a_{N-1},\qquad 
d_N=-(N+1)^2a_N.
\end{align}
With the wave normalizations fixed above, $\Wr_x(u_-,u_+)=2i\Omega$, so that
$A_{\rm{in}}=\Wr_x(u_H,u_+)/(2i\Omega)$. Replacing $u_+=e^{i\Omega x}m_+$ by $e^{i\Omega x}P_N$ in this Wronskian defines $A_N(z)$ at any point on the ray. At the matching point $z_R=a+iR$, the relation $\partial_x=f\partial_z$ gives
\begin{equation}\label{scalarAGL}
A_N(z_R)=\frac{(2i\Omega h_R-h_{x,R})P_N(z_R)+h_R f_R P_N'(z_R)}{2i\Omega}.
\end{equation}
Here, $h_R$, $h_{x,R}$ and $f_R$ denote the values of $h$, $\partial_x h$ and $f$ at $z_R$. The error in \eqref{scalarAGL} follows by differentiating the same
Wronskian along the ray. The equation for $h$ gives $(2i\Omega h-h_x)'=-v_s h$, where the prime denotes differentiation with respect to $z$. Hence, we have
\begin{equation}
\frac{\dd}{\dd z}[2i\Omega A_N(z)]=h(z)R_N(z).
\end{equation}
As $z\to a+i\infty$, we have $h\to A_{\rm{in}}$ and $h_x\to 0$. Since $P_N\to 1$ and $fP_N'\to 0$, it follows that $A_N(z)\to A_{\rm in}$. Integration from $z_R$ to infinity therefore gives the exact error formula
\begin{equation}\label{scalaridentityGL}
A_{\rm{in}}-A_N(z_R)=\frac{1}{2i\Omega}\int_{z_R}^{a+i\infty}h(t)R_N(t)~\dd t.
\end{equation}
It suffices to locate the QNMs with $\Re{\Omega}>0$ to obtain their partners with $\Re\Omega<0$. On the real exterior, the potential is real and the radial equation depends on $\Omega$ through $\Omega^2$. Complex conjugation therefore
takes the unit ingoing horizon wave and the unit outgoing wave at infinity at frequency $\Omega$ to the corresponding waves at $-\overline{\Omega}$ on the reflected contour. If $F_+$ and $F_-$ denote the physical continuations of the incoming amplitude into the right and left frequency half-planes, respectively, then $F_-(-\overline{\Omega})=\overline{F_+(\Omega)}$. Thus, each disk centered at $c_{\ell n}$ in the right half-plane has a reflected disk of the same radius centered at $-\overline{c_{\ell n}}$ with the same number of zeros counted
with multiplicity.

To turn the residual identity \eqref{scalaridentityGL} into a bound
for $|A_{\rm{in}}-A_N(z_R)|$, we estimate the Volterra kernel along
the ray $z=a+is$. The same kernel enters the forward equation for
$h$ and the backward equation for $m_+$. In both cases, we write $\Delta x=x(a+is_2)-x(a+is_1)=X+iY$ with $0\leq s_1<s_2$. Along this ray, $\Im{x}$ increases with $s$ and the slope of the curve in the complex $x$-plane is
\begin{equation}
\frac{\dd\Re{x}/\dd s}{\dd\Im{x}/\dd s}=\frac{s}{s^2+a(a-1)}.
\end{equation}
This slope attains its maximum at $s=\sqrt{a(a-1)}$. Since $X/Y$
is a weighted average of the slopes between the two endpoints, we have
\begin{equation}
 0\leq\frac{X}{Y}\leq\rho_a:=\frac{1}{2\sqrt{a(a-1)}}.
\end{equation}
Let us write $\Omega=p_0-iq_0$ with $p_0>0$ and $q_0\geq 0$. Moreover, we suppose that $q_0\rho_a<p_0$. This condition ensures that $e^{2i\Omega\Delta x}$ decays along every ordered increment. To quantify the resulting kernel bound, we set
\begin{equation}\label{kernelkGL}
\kappa=\frac{q_0+p_0\rho_a}{p_0-q_0\rho_a},\qquad
S=\sqrt{1+\kappa^2},\qquad
k=\frac{S}{(1+S)|\Omega|}.
\end{equation}
For $w=-2i\Omega\Delta x$, we have $T=\Re{w}=2(p_0 Y-q_0 X)>0$
and $|\Im{w}|/T\leq\kappa$, so $|w|\leq ST$. Integrating
$we^{-uw}$ over $0\leq u\leq 1$ gives $|1-e^{-w}|\leq S(1-e^{-T})$. The triangle inequality also gives $|1-e^{-w}|\leq 1+e^{-T}$. If we combine the two estimates, we obtain
\begin{equation}
|1-e^{-w}|\leq\min\bigl\{S(1-e^{-T}),\,1+e^{-T}\bigr\}\leq\frac{2S}{1+S}.
\end{equation}
The scalar kernel therefore satisfies
\begin{equation}
K(\Delta x)=\frac{e^{2i\Omega\Delta x}-1}{2i\Omega},\qquad 
|K(\Delta x)|\leq k<\frac{1}{|\Omega|}.
\end{equation}
Its derivative with respect to either $x$-endpoint is
$\pm e^{2i\Omega\Delta x}$ and hence, it has modulus at most one.
If both endpoints lie on the tail $s\geq R$ with
$R\geq\sqrt{a(a-1)}$, the slope decreases throughout the interval.
In that case we may replace $\rho_a$ in \eqref{kernelkGL} by $\rho_{a,R}=R/[R^2+a(a-1)]$. It remains to bound the potential and the residual on this tail. Since $U\dd x=v_s\dd z$ and $|a+is|^2=a^2+s^2$, the integral
of $|U\dd x|$ is bounded by
\begin{equation}
V_R=\int_R^\infty\left(\frac{L_\ell}{a^2+s^2}+\frac{1}{(a^2+s^2)^{3/2}}\right)~\dd s
=\frac{L_\ell}{a}\left[\frac{\pi}{2}-\arctan{\left(\frac{R}{a}\right)}\right]
+\frac{1}{a^2}\left(1-\frac{R}{\sqrt{a^2+R^2}}\right).
\end{equation}
Let $F_R$ be an upper bound for the residual integral $I_R=\int_R^\infty |R_N(a+is)|~\dd s$. The moments in \eqref{scalmoms} give one choice for $F_R$ and the estimate $M_2$ below gives a second. Sec.~\ref{certquad} specifies the elementary bound used to isolate the QNMs. Applying the forward Volterra estimate to $h$ in \eqref{scalaridentityGL} gives the direct bound
\begin{equation}\label{scdirectGL}
|A_{\rm{in}}-A_N(z_R)|\leq 
E_{\rm{dir}}:=\frac{F_Re^{kV_R}}{2|\Omega|}\bigl(|h_R|+k|h_{x,R}|\bigr).
\end{equation}
Alternatively, the backward equation bounds the errors in $m_+$ and
$\partial_x m_+$ at $z_R$ by $kF_R e^{kV_R}$ and $F_R e^{kV_R}$,
respectively. Inserting these bounds into the Wronskian formula \eqref{scalarAGL} gives the projected bound
\begin{equation}\label{scprojectGL}
|A_{\rm{in}}-A_N(z_R)|\leq 
E_{\rm{proj}}:=\frac{F_Re^{kV_R}}{2|\Omega|}\left(|h_R|+k|2i\Omega h_R-h_{x,R}|\right).
\end{equation}
At a fixed frequency with $A_{\rm{in}}\neq 0$, we have
$h_R\to A_{\rm{in}}$ and $h_{x,R}\to 0$ as $R\to\infty$. The derivative term in the direct bound therefore vanishes, while $|2i\Omega h_R-h_{x,R}|\to 2|\Omega A_{\rm{in}}|$ in the projected bound. At a QNM, however, the horizon solution
is purely outgoing at infinity, so $h=A_{\rm{out}}e^{2i\Omega x}m_+$ and $2i\Omega h-h_x=-A_{\rm{out}}e^{2i\Omega x}\partial_xm_+$. Since $m_+\to 1$ and $\partial_x m_+\to 0$, the ratio $|2i\Omega h-h_x|/|h|$ tends to zero. This cancellation explains why the projected bound can be sharper at a QNM.

The direct and projected estimates both require an upper bound $F_R$ for the residual integral $I_R$. Along the vertical ray $z=a+is$, we can obtain such a bound by integrating the two terms of $R_N$ separately. For $R>0$ and $j>1$, the required moments are
\begin{equation}\label{scalmoms}
J_j(a,R)=\int_R^\infty (a^2+s^2)^{-j/2}~\dd s
=\frac{a^{1-j}}{2}B_{a^2/(a^2+R^2)}\left(\frac{j-1}{2},\frac{1}{2}\right),
\end{equation}
where $B_x$ denotes the incomplete beta function. The triangle
inequality then gives $I_R\leq M_1:=|c_N|J_{N+2}(a,R)+|d_N|J_{N+3}(a,R)$. A second bound retains possible cancellation between the two terms
by first writing $R_N(z)=z^{-N-3}(c_Nz+d_N)$. Let us set $K_N=ac_N+d_N$. On the ray, the numerator is $s(ic_N+K_N/s)$. Since $t\mapsto|ic_N+K_Nt|$ is convex on
$[0,1/R]$, its maximum occurs at an endpoint. Thus, for $s\geq R$ we have $|c_N(a+is)+d_N|\leq C_*s$ with $C_*=\max\bigl\{|c_N|,|ic_N+K_N/R|\bigr\}$.
Integrating this bound gives
\begin{equation}
I_R\leq C_*\int_R^\infty\frac{s~\dd s}{(a^2+s^2)^{(N+3)/2}}=
\frac{C_*}{N+1}(a^2+R^2)^{-(N+1)/2}=:M_2.
\end{equation}
When both estimates are available, we take $F_R=\min\{M_1,M_2\}$. For parameters in an interval box, the bounds on the moduli must hold throughout that box. We can also exploit the decay of the exponential in the forward
solution. Let us write $\Delta x=x(a+is)-x(a+iR)$ and choose $\mu>0$ so that
$|e^{2i\Omega\Delta x}|\leq e^{-\mu(s-R)}$ for $s\geq R$. For example, the preceding ray estimate gives $\mu=2(p_0-q_0\rho_a)$, since $\Im{\Delta} x\geq s-R$. Let $F_w$ be an upper bound for the corresponding weighted residual
integral, $\int_R^\infty e^{-\mu(s-R)}|R_N(a+is)|~\dd s$. To see where this weight enters, we consider the solution with the potential set to zero and with the same endpoint data as $h$. It is
\begin{equation}
h_{\rm free}(a+is)=a_H+b_H e^{2i\Omega\Delta x},\qquad
a_H=h_R-\frac{h_{x,R}}{2i\Omega},\qquad
b_H=\frac{h_{x,R}}{2i\Omega}.
\end{equation}
In the residual integral, the constant term contributes at most $|a_H|F_R$, while the decaying term contributes at most $|b_H|F_w$. The remaining contribution comes from the potential. Summing the forward Volterra iterates of positive order gives $|h(a+is)-h_{\rm free}(a+is)|\leq (|a_H|+|b_H|)(e^{kV_R}-1)$ for $s\geq R$. Combining these estimates yields
\begin{equation}\label{EweightedGL}
|A_{\rm{in}}-A_N(z_R)|\leq E_{\rm{free}}:=\frac{|a_H|F_R+|b_H|F_w+(|a_H|+|b_H|)(e^{kV_R}-1)F_R}{2|\Omega|}.
\end{equation}
We may use the smallest of \eqref{scdirectGL}, \eqref{scprojectGL} 
and \eqref{EweightedGL}, provided each bound includes the numerical
uncertainty in the endpoint data. To evaluate $F_w$, we set $r_R=\sqrt{a^2+R^2}$ and $\lambda=R/r_R^2$. The convex function $t\mapsto|a+i(R+t)|$ lies above its tangent at $t=0$, so $|a+i(R+t)|\geq r_R(1+\lambda t)$ for $t\geq 0$. It follows that
\begin{equation}
\int_R^\infty e^{-\mu(s-R)}|a+is|^{-j}~\dd s\leq 
\frac{r_R^{-j}}{\lambda}e^{\mu/\lambda}E_j(\mu/\lambda),\qquad
E_j(b)=\int_1^\infty e^{-bt}t^{-j}~\dd t.
\end{equation}
The unweighted moment $J_j(a,R)$ also bounds the integral because
the exponential weight is at most one. Let $W_j$ denote the smaller
of these two bounds. The pointwise comparisons in Sec.~\ref{BenchSek} use
\begin{equation}
F_w=\min\bigl\{F_R,|c_N|W_{N+2}+|d_N|W_{N+3},C_*W_{N+2}\bigr\}.
\end{equation}
The last term follows from $|c_N(a+is)+d_N|\leq C_*s\leq C_*|a+is|$. The benchmark calculations evaluate $W_j$ with guard digits. For the rigorous zero counts, we use the elementary bound in Sec.~\ref{certquad} with outward-rounded interval arithmetic.

The decomposition of $h_{\rm{free}}$ also gives an explicit correction to $A_N(z_R)$. In the residual identity \eqref{scalaridentityGL}, we can integrate the constant part of $h_{\rm{free}}$ exactly. Only the exponentially decaying part requires numerical quadrature. Let us define
\begin{equation}
I_0=\int_{z_R}^{a+i\infty}R_N(t)~\dd t
=\frac{c_Nz_R^{-N-1}}{N+1}+\frac{d_Nz_R^{-N-2}}{N+2},\qquad
I_e=\int_{z_R}^{a+i\infty}e^{2i\Omega[x(t)-x(z_R)]}R_N(t)~\dd t.
\end{equation}
Replacing $h$ by $h_{\rm{free}}$ in the residual integral gives the
first corrected approximation
\begin{equation}\label{scalarcorrectedERG}
A_N^{[1]}=A_N(z_R)+\frac{a_H I_0+b_H I_e}{2i\Omega}.
\end{equation}
Its error is the integral of $(h-h_{\rm{free}})R_N$ divided by $2i\Omega$. The preceding Volterra estimate therefore gives
\begin{equation}\label{scalarcorrectedERGbound}
|A_{\rm{in}}-A_N^{[1]}|\leq\frac{(|a_H|+|b_H|)F_R}{2|\Omega|}\left(e^{kV_R}-1\right).
\end{equation}
To quantify the improvement, let us consider the uncorrected estimate obtained by inserting $|h|\leq(|a_H|+|b_H|)e^{kV_R}$ into \eqref{scalaridentityGL}. Its right-hand side has the same endpoint and residual factors as \eqref{scalarcorrectedERGbound}. The correction thus multiplies this analytic bound by $1-e^{-kV_R}$. For fixed nonzero frequency and fixed ray anchor $a$, this factor is $O(R^{-2})$ for the monopole, since $V_R\sim 1/(2R^2)$. For each fixed $\ell>0$, it is $O(R^{-1})$, since $V_R\sim L_\ell/R$. To include the numerical errors, it is convenient to collect the coefficients of the endpoint data in \eqref{scalarcorrectedERG}. With $P_N$ and $P_N'$ evaluated at $z_R$, we have
\begin{equation}
2i\Omega A_N^{[1]}=C_h h_R+C_x h_{x,R},\qquad
C_h=2i\Omega P_N+f_RP_N'+I_0,\qquad
C_x=-P_N+\frac{I_e-I_0}{2i\Omega}.
\end{equation}
Let $\epsilon_h$ and $\epsilon_{h_x}$ bound the absolute errors in the computed endpoint values. Moreover, let $\epsilon_0$ and $\epsilon_e$ bound the absolute errors in $I_0$ and $I_e$. If $\widetilde{a}_H$ and $\widetilde{b}_H$ are formed from the computed endpoint values at fixed $\Omega$, then
\begin{equation}
|a_H|\leq a_*:=|\widetilde{a}_H|+\epsilon_h+\frac{\epsilon_{h_x}}{2|\Omega|},\qquad
|b_H|\leq b_*:=|\widetilde{b}_H|+\frac{\epsilon_{h_x}}{2|\Omega|}.
\end{equation}
The combined contribution of the endpoint and integral errors is
therefore bounded by the quantity $(|C_h|\epsilon_h+|C_x|\epsilon_{h_x}+a_*\epsilon_0+b_*\epsilon_e)/(2|\Omega|)$, where the coefficient moduli are bounded over the integral
enclosures. The analytic remainder in \eqref{scalarcorrectedERGbound} also uses $a_*+b_*$ as the upper bound for $|a_H|+|b_H|$. The refinement tests below measure the effect of the correction at fixed endpoints. For the zero counts in Sec.~\ref{certSEK}, we evaluate the corrected expression with outward-rounded enclosures for the integrals, $P_N$ and $P_N'$ at the enclosed parameter values,
using the full complex rectangles for the endpoint data. At the fundamental monopole center $c_{00}$, the real and imaginary components of $h_R$ each have width below $4.877\times10^{-56}$. For $h_{x,R}$, both widths are below $2.278\times10^{-61}$. With these enclosures, the remaining analytic tail at $(R,N)=(80,46)$ is bounded by $4.839\times10^{-41}$.

\section{Frobenius resonance and the limit of the normalized solution}\label{frobeniusSec}

The connection coefficient studied above depends on the choice of
the solution continued from a regular singularity. We now examine
how to follow the solution normalized at $z=0$ when the Frobenius
exponents become resonant. These exponents are $0$ and $-\beta$. For $\beta\notin\mathbb{Z}$, the exponent-zero solution $H_0$ with $H_0(0)=1$ has the expansion
\begin{equation}
H_0(z)=\sum_{n=0}^{\infty}h_n z^n,\qquad h_0=1,\qquad h_{-1}=0.
\end{equation}
Substitution into the CHE gives
\begin{equation}\label{hrecGL}
(n+1)(n+\beta+1)h_{n+1}=[n(n+\beta+\gamma+1-\alpha)+B]h_n+[\alpha(n-1)+A]h_{n-1}
\end{equation}
for $n\in\mathbb{N}_0$. At $\beta=-N$ with $N\geq 1$, the coefficient of $h_N$ vanishes in the equation with $n=N-1$. If the right-hand side is nonzero, the normalized power series cannot be continued past this step. If it vanishes, the recurrence leaves $h_N$ free and the condition $H_0(0)=1$ alone no longer determines the solution. To preserve the compatibility condition without dividing by a vanishing factor, we define $p_n=n!(\beta+1)_n h_n$ away from
resonance, where $(\beta+1)_n$ is the rising factorial. The initial values are $p_0=1$ and $p_1=B$ and
\begin{equation}
p_{n+1}=[n(n+\beta+\gamma+1-\alpha)+B]p_n+n(n+\beta)[\alpha(n-1)+A]p_{n-1}
\end{equation}
with $n\geq 1$. This recurrence extends each $p_n$ polynomially in the parameters. At $\beta=-N$, the compatibility condition is precisely $p_N=0$. The same polynomials give a regularization of $H_0$, i.e.
\begin{equation}\label{PhiGL}
\Phi(z)=\frac{H_0(z)}{\Gamma(\beta+1)}=
\sum_{n=0}^{\infty}\frac{p_n z^n}{n!\Gamma(n+\beta+1)}.
\end{equation}
The series defines $\Phi$ at resonance as well. Its coefficients are entire in the parameters and grow at most polynomially in $n$ on compact parameter sets, as follows from the large-$n$ recurrence \eqref{hrecGL}. The series therefore converges locally uniformly for $|z|<1$. Its sum depends holomorphically on the parameters and this dependence persists under continuation along a fixed path
avoiding $0$ and $1$. The following theorem constructs a basis that remains well defined even when $\Phi$ vanishes identically and identifies the solution
line selected along a given parameter path.
\begin{theorem}
Let us fix $N\geq 1$ and set $\varepsilon=\beta+N$. Moreover, we define
\begin{equation}
\kappa=\frac{p_N}{N!},\qquad
S(z)=z^{-\beta}\Heun(\alpha,-\beta,\gamma,\delta,\eta;z)
\end{equation}
on a fixed branch of $\log{z}$. Then, 
\begin{equation}\label{FrameGL}
F=\frac{\Phi-\kappa S}{\varepsilon}
\end{equation}
extends holomorphically in the parameters across $\varepsilon=0$. The solutions $F$ and $S$ remain linearly independent there, including at points where $\kappa=0$. Let $[y]$ denote the line spanned by a nonzero solution $y$. For $\varepsilon\neq 0$ sufficiently small, the normalized solution
satisfies
\begin{equation}\label{LineGL}
[H_0]=[\Phi]=[\varepsilon F+\kappa S].
\end{equation}
At a resonant point with $\kappa\neq 0$, this line extends as $[S]$. At a common zero of $\varepsilon$ and $\kappa$, its limit depends on the limiting projective ratio $[\varepsilon:\kappa]$, whenever that ratio exists along the chosen path.
\end{theorem}
\begin{proof}
At $\beta=-N$, the reciprocal gamma factors in \eqref{PhiGL} vanish for $0\leq n<N$. The coefficient of $z^N$ is $p_N/N!=\kappa$. Since $S(z)=z^N(1+O(z))$ at resonance, the Frobenius recurrence for the exponent $N$ gives $\Phi=\kappa S$.
Thus, the numerator in \eqref{FrameGL} vanishes on the entire hypersurface $\varepsilon=0$. Holomorphic division by $\varepsilon$ gives the asserted extension. To verify independence, we choose $\log{z}$ and $\log{(1-z)}$ real on
$0<z<1$ and continue them along the chosen spatial path. For $\varepsilon\neq 0$, Abel's identity and the leading Frobenius coefficients give
\begin{equation}
\Wr(F,S)=-\frac{\beta}{\varepsilon\Gamma(\beta+1)}e^{-\alpha z}z^{-\beta-1}(1-z)^{-\gamma-1}.
\end{equation}
The prefactor tends to $(-1)^{N-1}N!$ as $\varepsilon\to 0$. Hence, the Wronskian remains nonzero at resonance, independently of the value of $\kappa$. Finally, let $F_0$ and $S_0$ denote the two solutions at a common
zero of $\varepsilon$ and $\kappa$. Along a path on which $\kappa/\varepsilon\to t\in\mathbb{C}$, \eqref{LineGL} gives the limiting line $[F_0+tS_0]$. If $\varepsilon/\kappa\to 0$, the limiting line is $[S_0]$. These lines are distinct because $F_0$ and $S_0$ are independent. On any two-parameter slice where $\varepsilon$ and $\kappa$ are local coordinates, the paths $\kappa=t\varepsilon$ realize every finite slope $t$.
\end{proof}
The reflection $z\mapsto1-z$ sends the parameter tuple to
$(-\alpha,\gamma,\beta,-\delta,\eta+\delta)$ and carries the same
construction to the regular singularity at $z=1$. At $\beta=0$, the two exponents coincide and $S=H_0$. The quotient $(S-H_0)/\beta$ then extends holomorphically in the parameter and supplies a logarithmic companion to $H_0$ at $\beta=0$. For positive-integer $\beta$, the exponent-zero solution $H_0$ remains regular and interchanging the two exponents gives the corresponding
construction for its companion.

We now use the frame $(F,S)$ to determine which limiting solution
has vanishing exponential coefficient at infinity. Let us consider a point
where $\varepsilon=\kappa=0$ and suppose that $\varepsilon$ and
$\kappa$ form part of a local coordinate system in parameter space. We hold the remaining coordinates fixed and write $\kappa=\varepsilon t$. For $\varepsilon\neq 0$, the ratio $t=\kappa/\varepsilon$ specifies the slope of approach to the resonant point. Equation~\eqref{FrameGL} then gives $\Phi=\varepsilon(F+tS)$. Removing the common factor $\varepsilon$ yields the representative $F+tS$, whose connection coefficient is
\begin{equation}
\Bcal_{\rm{res}}(\varepsilon,t)=\Bcal[F+tS]=\Bcal[F]+t\Bcal[S].
\end{equation}
Here, the solutions and the connection functional are evaluated at
$(\varepsilon,\kappa)=(\varepsilon,\varepsilon t)$ with the spatial
branch and continuation path fixed. The coefficient is holomorphic
in $(\varepsilon,t)$ and the preceding estimates hold uniformly on
compact parameter sets with a common positive damping margin. For $\varepsilon\neq 0$, its relation to the original normalization is
\begin{equation}
\Bcal[H_0]=\varepsilon\Gamma(1-N+\varepsilon)\Bcal_{\rm res}(\varepsilon,t).
\end{equation}
The prefactor extends to the nonzero value $(-1)^{N-1}/(N-1)!$ at $\varepsilon=0$, so this change of normalization preserves the local zero condition. At $\varepsilon=0$, all finite slopes $t$ give the same differential
equation. Its algebraic solution at infinity spans the kernel of $\Bcal$, so exactly one solution line satisfies the condition at infinity. To identify it, we write $F_0$ and $S_0$ for the frame at the common zero. If $\Bcal[S_0]\neq 0$, the equation $\Bcal_{\rm{res}}(0,t)=\Bcal[F_0]+t\Bcal[S_0]=0$ has the unique
solution $t_*=-\Bcal[F_0]/\Bcal[S_0]$. Since $\partial_t\Bcal_{\rm{res}}(0,t_*)=\Bcal[S_0]\neq 0$, the holomorphic implicit function theorem gives a unique holomorphic curve $t=t(\varepsilon)$ of zeros near $(0,t_*)$. If
$\Bcal[S_0]=0$, the kernel is instead spanned by $S_0$. This line has infinite slope and is represented by $s=0$ in the reciprocal variable $s=\varepsilon/\kappa$. For numerical evaluation near resonance, the subtraction in \eqref{FrameGL} can lose precision. To evaluate $F$ at fixed slope $t$, we set $G_t(\varepsilon)=\Phi(\varepsilon,\varepsilon t)-\varepsilon tS(\varepsilon,\varepsilon t)$, where the spatial argument is held fixed. Since $G_t(0)=0$, we have $F(\varepsilon,\varepsilon t)=\int_0^1 G_t'(u\varepsilon)~\dd u$. The derivative here is taken along the family
$\kappa=\varepsilon t$. Alternatively, one may use the Taylor
coefficients of $G_t$. Let us suppose $G_t$ is holomorphic on a neighborhood
of $|\varepsilon|\leq r$ and $|G_t|\leq M_G$ on $|\varepsilon|=r$. If $T_m$ is the Taylor polynomial of degree $m$ for $F(\varepsilon,\varepsilon t)$ at $\varepsilon=0$, Cauchy's estimate gives
\begin{equation}
\bigl|F(\varepsilon,\varepsilon t)-T_m(\varepsilon)\bigr|\leq 
\frac{M_G}{r}\frac{(|\varepsilon|/r)^{m+1}}{1-|\varepsilon|/r},\qquad |\varepsilon|<r.
\end{equation}
In a QNM problem, the frequency dependence of the equation prescribes the path through parameter space. If the regularized solution vanishes at an exceptional frequency, its first nonzero Taylor coefficient along that path determines the
limiting solution line. To decide whether the corresponding Green function has a pole, one must also compare the orders of vanishing of its numerator and denominator along the same path. A pole survives when the denominator vanishes to higher order \cite{BDV,Choun,Kubota}. In the later example, we can vary the accessory parameter independently. We use that freedom to determine the slope $t$ for which the selected solution has algebraic behavior at infinity.

\section{Continuation of a zero of the connection coefficient through resonance}\label{accessorySEK}

We now choose a family for which the accessory parameter selecting the algebraic solution at infinity can be found explicitly at resonance. This gives the starting value for continuing the zero of the connection coefficient as $\varepsilon$ varies. Let
\begin{equation}\label{Beispiel}
\alpha=\frac{7}{10},\qquad
\gamma=\frac{2}{5},\qquad
\delta=\frac{1}{5},\qquad
\beta=-1+\varepsilon,\qquad
\eta=\frac12+\left(t-\frac{7}{20}\right)\varepsilon.
\end{equation}
For this family, $N=1$ and the coefficients of the confluent Heun
equation satisfy
\begin{equation}
A=\frac{69}{100}+\frac{7}{20}\varepsilon,\qquad
\kappa=p_1=B=\varepsilon t.
\end{equation}
For $\varepsilon\neq 0$ near zero, the first step of the Frobenius recurrence \eqref{hrecGL} gives $H_0'(0)=t$. Thus, $t$ is also the initial slope of the solution normalized by $H_0(0)=1$. At $\varepsilon=0$, the singular terms at $z=0$ cancel and the equation reduces to
\begin{equation}
(z-1)y''(z)+\left[\alpha(z-1)+\frac75\right]y'(z)+\frac{69}{100}y(z)=0.
\end{equation}
Since the origin is an ordinary point, let $u_0$ and $u_1$ denote
the solutions with initial data $(u_0(0),u_0'(0))=(1,0)$ and
$(u_1(0),u_1'(0))=(0,1)$. All values of $t$ give the same limiting
equation, but the initial slope specifies which solution is reached. For fixed $t$, the limit of $H_0$ is $u_0+t u_1$. To determine which slope gives algebraic behavior at infinity, we set $w=\alpha(1-z)$ and write $y(z)=Y(w)$. The limiting equation becomes Kummer's equation
\begin{equation}
wY''(w)+(b_K-w)Y'(w)-a_KY(w)=0,\qquad
a_K=\frac{69}{70},\qquad 
b_K=\frac{7}{5},
\end{equation}
where the derivatives are taken with respect to $w$. Along the
negative real $z$-axis, $w$ tends to positive infinity and Tricomi's
solution satisfies $U(a_K,b_K,w)\sim w^{-a_K}$. On the branch
$\arg{z}=\pi$, the normalization $y_a(z)\sim z^{-a_K}$ therefore gives
\begin{equation}
y_a(z)=\alpha^{a_K}e^{-i\pi a_K}U\left(a_K,b_K,\alpha(1-z)\right).
\end{equation}
The integral representation of $U$ gives $U(a_K,b_K,\alpha)>0$, so $y_a(0)\neq 0$. Dividing $y_a$ by its value at the origin gives the solution with unit initial value. Its initial slope is
\begin{equation}\label{tstern}
t_*=\frac{y_a'(0)}{y_a(0)}=\alpha a_K\frac{U(a_K+1,b_K+1,\alpha)}{U(a_K,b_K,\alpha)}\approx 0.74745379.
\end{equation}
It remains to check that this zero is simple in $t$. The kernel of
$\Bcal$ is spanned by $y_a$ and $u_1$ is independent of $y_a$
because $u_1(0)=0$, $u_1'(0)=1$ and $y_a(0)\neq 0$. Hence, 
$\Bcal[u_1]\neq 0$. By linearity, we have
\begin{equation}
\frac{\partial}{\partial t}\Bcal[u_0+t u_1]=\Bcal[u_1].
\end{equation}
The connection coefficient therefore has a simple zero at $t=t_*$, as required for its local continuation in $\varepsilon$.

\subsection{A branch of simple zeros on the full interval
\texorpdfstring{$0\leq\varepsilon\leq 10^{-3}$}{0 to 0.001}}
\label{certSEK-apparent}

We now show that the simple zero at $\varepsilon=0$ continues
throughout $0\leq\varepsilon\leq 10^{-3}$. We first obtain uniform
bounds for the solution near the origin. For the family
\eqref{Beispiel}, we have $A=69/100+7\varepsilon/20$ and
$B=\varepsilon t$. Taking $h_0=1$ and $h_1=t$ gives the recurrence
\begin{equation}
h_{n+1}=\frac{[n(n+\varepsilon-3/10)+\varepsilon t]h_n+[(7/10)(n-1)+A]h_{n-1}}
{(n+1)(n+\varepsilon)},\qquad n\geq 1,
\end{equation}
which remains regular at $\varepsilon=0$. On the complex parameter
set $|\varepsilon|\leq 2\times10^{-3}$ and $|t|\leq 1$, the
denominator has modulus at least $(n+1)(n-0.002)$. The moduli of
the two coefficients in the numerator are bounded by
$n(n+0.302)+0.002$ and $0.7n+0.0107$, respectively. The two
multipliers in the recurrence are therefore bounded by $2$ and $1$ and induction gives $|h_n|\leq 3^n$. Let $H_J$ denote the Taylor polynomial of $H$ through degree $J$. At $z=-1/8$, we set $s=3|z|=3/8$. Since $|h_n z^n|\leq s^n$,
summing the geometric tail gives $|H(z)-H_J(z)|\leq s^{J+1}/(1-s)$. For the derivative, each omitted term satisfies $|nh_nz^{n-1}|\leq 3n s^{n-1}$. Summing over $n\geq J+1$ gives
$|H'(z)-H_J'(z)|\leq 3\sum_{n=J+1}^{\infty}n s^{n-1}
=3s^J(J+1-Js)/(1-s)^2$. These two tail bounds give locally uniform convergence of the series for $H$ and $H'$ in the parameters. Hence, the initial data at $z=-1/8$ are jointly holomorphic in $(\varepsilon,t)$ near the real parameter range used below. On the real rectangle $|\varepsilon|\leq 10^{-3}$,
$0.74\leq t\leq0.75$, outward-rounded evaluation gives $0.9147<H(-1/8)<0.9162$ and $0.6086<H'(-1/8)<0.6207$. To locate zeros by a sign change, we remove the constant phase of the connection coefficient on the negative real ray. Let us set $z=-x$ with $x>0$ and write $\widetilde{q}(z)=e^{\alpha z}(-z)^{u-\rho}(1-z)^vH(z)$. On the chosen branch, $\log{z}$ and $\log{(z-1)}$ both have imaginary
part $\pi$. Hence $q=e^{i\pi(u-\rho+v)}\widetilde{q}$ and $\mathcal{B}=e^{i\pi(u-\rho+v)}\widetilde{\mathcal{B}}$. For real parameters, $H(-x)$ is real and the factors multiplying it in $\widetilde{q}$ are positive. Thus, $\widetilde{\mathcal{B}}$ is real and has the same zeros as $\mathcal{B}$. For the four values of $\varepsilon$ in Table~\ref{accessoryTAB},
we evaluate $H$ and $H'$ at $z=-1/8$ with $J=270$ and continue both components to $z=-60$. At a step starting at $z=-x$, we use a Taylor polynomial of degree $210$ for each component, a Cauchy disk of radius $x/2$ and a step length at most $x/8$. Each remainder is included in the enclosure passed to the next step.
At $z=-60$, we use an inverse-power expansion of degree $42$ and bound its residual integral with the enclosed endpoint data.
\begin{table}[htbp]
\centering\small
\caption{Brackets for four zeros of the real connection coefficient. The displayed values of $\varepsilon$ and $m$ are exact rationals. For $r_t=10^{-28}$, outward-rounded evaluation gives
$\widetilde{\mathcal{B}}(\varepsilon,m-r_t)>0$ and
$\widetilde{\mathcal{B}}(\varepsilon,m+r_t)<0$ in every row.}
\label{accessoryTAB}
\begin{tabular}{cc}
\hline
$\varepsilon$ & Midpoint $m$ of the bracket $[m-r_t,m+r_t]$ \\
\hline
$0$       & $0.7474537865533673590405589901$ \\
$10^{-7}$ & $0.7474538155896238054048569455$ \\
$10^{-5}$ & $0.7474566901786279866189859707$ \\
$10^{-3}$ & $0.7477441452401204816551441447$ \\
\hline
\end{tabular}
\end{table}
To connect the four zeros, we use the differential equation on the
entire ray. With $Y(x)=H(-x)$, we define
\begin{equation}
P(x)=e^{-\alpha x}x^\varepsilon(1+x)^{1+\gamma},\qquad
w(x)=\frac{P(x)}{x(1+x)},\qquad
\mathcal{L}_sY=-(PY')'+AxwY,
\end{equation}
where primes now denote differentiation with respect to $x$. The
equation and origin data become $\mathcal{L}_sY=\varepsilon t wY$, $Y(0)=1$ and $Y'(0)=-t$. The following theorem places the four tabulated zeros on a single
real analytic branch and bounds its location at every intermediate
value of $\varepsilon$.
\begin{theorem}\label{accessorycurve}
For each real $\varepsilon\in[0,10^{-3}]$, the connection coefficient has exactly one zero in the interval
\begin{equation}
\frac{2}{5}<t<\frac{A}{\alpha}=\frac{69}{70}+\frac{\varepsilon}{2}.
\end{equation}
This zero is simple in $t$. It defines a real analytic function
$t(\varepsilon)$ that extends holomorphically to a neighborhood of
each point of $[0,10^{-3}]$, including both endpoints. The branch
starts at the Tricomi value \eqref{tstern} and lies in the bracket
of Table~\ref{accessoryTAB} at each of the four listed parameter
values.
\end{theorem}
\begin{proof}
We first establish uniqueness and simplicity for $\varepsilon>0$.
At an accessory zero, $Y$ has algebraic behavior at infinity.
The exponential decay of $P$ therefore makes the boundary term
there vanish in the integrated Lagrange identity. At the origin,
$P(x)\sim x^\varepsilon$ and $w(x)\sim x^{\varepsilon-1}$, while
$Y$ and $Y'$ remain bounded. Thus, the boundary term at zero also
vanishes and $w|Y|^2$ is integrable. Multiplying the equation by
$\overline{Y}$, integrating and taking imaginary parts gives $\varepsilon\,\Im(t)\int_0^\infty w|Y|^2~\dd x=0$. Since $w>0$ and $Y(0)=1$, every such zero is real. Let us consider a zero with $\gamma\leq t\leq A/\alpha$, where $\gamma=2/5$. Throughout this interval, $|t|\leq69/70+1/2000<1$. The origin estimate gives
\begin{equation}
|Y(x)-1|\leq\frac{3x}{1-3x}\leq\frac35,\qquad 
0\leq x\leq\frac18,
\end{equation}
so $Y$ is positive there. For $x\geq 1/8$, we also have
$Ax-\varepsilon t\geq 0.69/8-0.001>0$. If $Y$ vanished at some
$x_0\geq 1/8$, integration from $x_0$ to infinity would give $\int_{x_0}^\infty
\left[P|Y'|^2+(Ax-\varepsilon t)w|Y|^2\right]~\dd x=0$, which is impossible for this nonzero solution. Thus, every eigenfunction belonging to a zero in the closed interval is positive on $[0,\infty)$. For fixed $\varepsilon>0$, the Lagrange identity would make the eigenfunctions of two distinct zeros
orthogonal with respect to $w$. Their positivity rules this out. To prove simplicity, let us suppose that both the connection coefficient
and its $t$-derivative vanish at a zero. Then, $Y_t$ also has at
most algebraic growth at infinity. Indeed, the growing exponential
component and its coefficient derivative both vanish, while the
normalized algebraic solution and its $t$-derivative satisfy
polynomial bounds by holomorphy and Cauchy's estimate on the
chosen sector. At fixed $\varepsilon$, we have $(\mathcal{L}_s-\varepsilon t w)Y_t=\varepsilon wY$ with $Y_t(0)=0$ and $Y_t'(0)=-1$. The Lagrange identity for $Y$ and $Y_t$ has vanishing boundary terms at both endpoints and would give
$\varepsilon\int_0^\infty wY^2\,\dd x=0$. This contradiction
proves simplicity. At $\varepsilon=0$, simplicity follows from the
preceding Tricomi calculation, since the coefficient is affine in
$t$ with nonzero slope $\mathcal{B}[u_1]$. It remains to prove existence throughout the interval. For $b=\gamma$ and $b=A/\alpha$, we take $\phi_b(x)=(1+x)^{-b}$. Direct substitution gives
\begin{equation}
\mathcal{L}_s\phi_b=(b\varepsilon+D_b)w\phi_b,\qquad
D_b(x)=(A-\alpha b)x+b(\gamma-b)\frac{x}{1+x}.
\end{equation}
For every $x>0$, $D_\gamma(x)>0$ and $D_{A/\alpha}(x)<0$. These signs first locate the Tricomi slope at $\varepsilon=0$. The normalized Tricomi solution $Y_*$ is positive on $[0,\infty)$ by its integral representation. Since $P(0)=1$ in this case, $Y_*'(0)=-t_*$ and $\phi_b'(0)=-b$, the Lagrange identity gives $t_*-b=\int_0^\infty wY_*\phi_b D_b~\dd x$. Taking the two values of $b$ shows that $\gamma<t_*<A(0)/\alpha$. For $\varepsilon>0$, let us suppose a zero occurred at either boundary $t=b$. Its solution $Y$ would be positive by the argument above. The Lagrange identity for $Y$ and $\phi_b$ now has zero boundary terms and gives $\int_0^\infty wY\phi_b D_b~\dd x=0$. The integrand has a strict sign for each choice of $b$, so neither
boundary can contain a zero. At $\varepsilon=0$, the real affine
coefficient has opposite signs at the two boundaries because its
simple zero lies strictly between them. The two boundary values of
$\widetilde{\mathcal{B}}$ are continuous in $\varepsilon$ and remain
nonzero, so their signs persist throughout $[0,10^{-3}]$. The
intermediate value theorem now gives an interior zero for every $\varepsilon$ in this interval. Finally, the origin series and Theorem~\ref{VolterraTH} give joint holomorphy of the connection coefficient near each simple zero.
The implicit function theorem yields a local holomorphic root, also at $\varepsilon=0$ and $\varepsilon=10^{-3}$. Conjugation symmetry makes this root real for nearby real $\varepsilon$. By continuity it remains in the open interval $2/5<t<A/\alpha$, where uniqueness makes the local branches agree on their overlaps. At each of the four parameter values in Table~\ref{accessoryTAB}, the tabulated bracket lies within this
interval and its endpoints give opposite signs of
$\widetilde{\mathcal B}$. It therefore contains the corresponding
value of $t(\varepsilon)$.
\end{proof}

\section{Numerical comparisons and interval enclosures}\label{BenchSek}

We first test the connection formula for two sets of complex parameters
in the five-parameter CHE. In each case, we compute the exponential
connection coefficient $\Bcal[H_0]$ for the solution analytic at the
origin and normalized by $H_0(0)=1$. Table~\ref{genericTAB} gives
the parameters and the enclosures obtained by interval arithmetic.
\begin{table}[htbp]\centering\small
\caption{Parameters and enclosures for the exponential connection
coefficient $\Bcal[H_0]$ in cases A and B. The terminating decimals
in the upper panel are exact. In the lower panel, each lower endpoint
is rounded down and each upper endpoint is rounded up.}
\label{genericTAB}
\begin{tabular}{ccl}
\toprule
Case & Parameter & Value\\
\midrule
A & $(\alpha,\beta,\gamma)$
  & $(-1.2+0.3i,\ 0.3+0.2i,\ -0.4+0.1i)$\\
  & $(\delta,\eta)$ & $(0.2-0.15i,\ 0.6+0.05i)$\\
B & $(\alpha,\beta,\gamma)$
  & $(0.8+0.6i,\ -0.2+0.15i,\ 0.4-0.25i)$\\
  & $(\delta,\eta)$ & $(0.35+0.2i,\ -0.1+0.4i)$\\
\bottomrule
\end{tabular}
\par\medskip
\begin{tabular}{ccll}
\toprule
Case & Component & Lower endpoint & Upper endpoint\\
\midrule
A & $\Re\Bcal$ & $-0.306015253608359116222223426473$
               & $-0.306015253608359116222223426347$\\
A & $\Im\Bcal$ & $\phantom{-}0.575567504362596887600953170078$
               & $\phantom{-}0.575567504362596887600953170205$\\
B & $\Re\Bcal$ & $\phantom{-}0.5537762471318039728382188$
               & $\phantom{-}0.5537762471318039728382472$\\
B & $\Im\Bcal$ & $\phantom{-}0.8443876927568560589000227$
               & $\phantom{-}0.8443876927568560589000510$\\
\bottomrule
\end{tabular}
\end{table}
For the first calculation we use the central damping ray
$z=cr$, where $c=-\overline{\alpha}/|\alpha|$ and
$0<\arg{c}<2\pi$. From the matching point $(1+i)/2$, we follow the
ray of argument $\pi/4$ to radius $2$. Between the angles $\pi/4$ and $\arg{c}$, the path follows chords inscribed in the radius-$2$ arc. Successive vertices differ in argument by at most $0.12$ radians, so each chord stays outside the unit circle. The final segment follows the ray to $z_R=cR$. Continuing the logarithms of $z$ and
$z-1$ along this path fixes the phase of the reported coefficient. At 75 decimal digits of working precision, with endpoint radius $R=96$ and truncation order $N=48$, the calculation gives the following reference values, rounded to 20 decimal places
\begin{align}
\Bcal_A&\approx-0.30601525360835911622
                +0.57556750436259688760i,\\
\Bcal_B&\approx\phantom{-}0.55377624713180397284
                +0.84438769275685605890i.
\end{align}
Applied to the computed endpoint states, the direct estimate \eqref{EdirectGL} gives tail bounds of $2.51\times 10^{-42}$ and $2.55\times 10^{-35}$, respectively. These bounds treat the endpoint states as exact. The interval calculation below also accounts for the error accumulated in reaching them. Increasing $(R,N)$ from $(96,48)$ to $(128,64)$ changes the forward coefficient by $2.4310\times 10^{-42}$ in A and $2.3950\times 10^{-35}$ in B, about $97\%$ and $94\%$ of the respective tail bounds at $(96,48)$. At $(128,64)$ the corresponding bounds decrease to $1.12\times 10^{-55}$ and $4.65\times 10^{-47}$. Keeping $R$ and $N$ fixed at these values, we raised the working precision from 75 to 95 decimal digits, increased the Taylor order from 80 to 92, reduced the step fraction and placed the chord vertices on the circle of radius $3$, preserving the homotopy class of the path. Under these combined changes, the computed coefficients varied by $5.54\times 10^{-71}$ in A and $3.78\times 10^{-68}$ in B. At $(R,N)=(96,48)$, comparing the forward and backward evaluations before rounding gave absolute differences of approximately $1.4\times 10^{-53}$ in A and $9.7\times 10^{-51}$ in B. Rounding the backward coefficients to 45 significant digits for storage increases the apparent differences to about $6\times 10^{-46}$. For fixed $R$ and $N$, conservation of the weighted Wronskian makes the two evaluations identical in exact arithmetic. Their agreement therefore checks the implementation of
the gauges and the two directions of transport. The Tricomi example in Sec.~\ref{accessorySEK} supplies a separate check against an
exact special-function value. To enclose the full coefficient, we use a second implementation with outward-rounded interval arithmetic. At $z=(1+i)/64$, a geometric majorant for the recurrence \eqref{hrecGL} bounds the omitted terms
in the origin series for both $H_0$ and $H_0'$. We initialize the gauge \eqref{qGL} there using the principal logarithms of $z$ and $z-1$. We then transport $q$ and $q'$ along polygonal paths using Taylor polynomials of degree $192$ and include the Cauchy remainder at each step. The interval calculation uses the positive real ray in A and the negative real ray approached from above in B. In each case, the polygonal path approaches its terminal ray through the upper half-plane and that ray lies in the same open damping sector as the central ray used for the point calculation. We can therefore deform one terminal
ray into the other within the sector while continuing the same
logarithms and the same normalized algebraic solution at infinity. The two calculations thus evaluate the same complex coefficient, including its phase. At $R=64$ we apply \eqref{EdirectGL} with $N=32$ to the enclosed
endpoint state. The transport takes 471 steps in A and 491 in B. The resulting
rectangles contain the refined point values when compared at their
stored precision. After outward rounding for Table~\ref{genericTAB},
the largest component half-width is $6.35\times 10^{-29}$ in A and
$1.42\times 10^{-23}$ in B. 

We next use three Schwarzschild scalar modes to examine how the choice of endpoint height $R$ and truncation order $N$ affects the time required to locate a zero of $A_{\rm{in}}$. We compare the fixed choice $(R,N)=(140,65)$ with two adaptive choices, one based on our earlier error bound and the other on the revised bound. In each adaptive calculation, we first select $(R,N)$ using conservative parameter bounds on a frequency disk of radius $0.01$, then keep that pair fixed throughout the root search. The selection target of
$10^{-25}$ applies only to the error in the outgoing state. All three methods use the same backward propagation of the outgoing solution, with 40-digit arithmetic, Taylor order $48$, a step fraction of $0.20$ and 180 terms in the horizon expansion. For each mode, the three searches start from the same rounded frequency. Table~\ref{adaptiveTAB} gives the selected pairs and the measured root search times.
\begin{table}[htbp]
\centering\small
\caption{Endpoint settings and root search times for three scalar
modes. The columns headed Earlier and Revised identify the bound
used to select $(R,N)$ at the common outgoing-state error target
of $10^{-25}$. Each time is a wall-clock measurement from a single
run, rounded to the nearest hundredth of a second.}
\label{adaptiveTAB}
\begin{tabular}{@{}ccccrrr@{}}
\toprule
 & \multicolumn{3}{c}{Endpoint settings $(R,N)$}
 & \multicolumn{3}{c}{Root search time (s)}\\
\cmidrule(lr){2-4}\cmidrule(l){5-7}
Mode $(\ell,n)$ & Fixed & Earlier & Revised & Fixed & Earlier & Revised\\
\midrule
$(0,0)$ & $(140,65)$ & $(105,49)$ & $(105,47)$ & 10.39 & 8.63 & 8.79\\
$(2,0)$ & $(140,65)$ & $(40,47)$  & $(35,62)$  & 29.72 & 9.87 & 8.74\\
$(0,2)$ & $(140,65)$ & $(30,40)$  & $(30,39)$  & 34.83 & 8.10 & 8.21\\
\bottomrule
\end{tabular}
\end{table}
Both adaptive choices shortened the search for all three modes
relative to the fixed settings. For $(\ell,n)=(2,0)$, the revised
bound selected a shorter ray and a higher truncation order. The
measured time fell from $9.87$~s to $8.74$~s. From the displayed
times, the fractional reduction is $1-8.74/9.87\approx 11.45\%$,
equivalent to an increase of $9.87/8.74-1\approx 12.93\%$ in
reciprocal time. For the other two modes, the revised bound
selected the same endpoint height and a slightly lower truncation
order. Both runs took slightly longer. To compare the error bounds themselves, we evaluated both at the $(R,N)$ selected by the revised bound for each mode. The ratios of the earlier pointwise outgoing-state bound to the revised one were
approximately $2.65$, $41.9$ and $2.58$ for $(0,0)$, $(2,0)$,
and $(0,2)$, respectively.

We now propagate the horizon solution outward and use \eqref{scalarAGL} to evaluate the incoming amplitude at the finite endpoint $z_R$. For each of the three modes in Table~\ref{forwardTAB}, we locate a zero of the resulting
approximation $A_N$ before comparing its frequency with an independent continued-fraction calculation. In the dimensionless frequency $\Omega=2M\omega$, the forward searches give
\begin{align}
\Omega_{00}&\approx
  0.2209098781608393717509230-0.2097914341737619175634781i,\\
\Omega_{20}&\approx
  0.9672877444214259734555589-0.1935175519565757253173075i,\\
\Omega_{02}&\approx
  0.1514838710703515259404433-1.2021571800716070281873120i.
\end{align}
\begin{table}[htbp]
\centering\small
\caption{Scalar Schwarzschild root searches at endpoint height $R$
and truncation order $N$. Forward propagation and backward matching
use the same $(R,N)$ in each row. Elapsed times are rounded to the
nearest hundredth of a second. The frequency difference
$|\Omega_{\rm{fwd}}-\Omega_{\rm{CF}}|$ uses a finite-depth
continued-fraction reference and is rounded to the nearest three
significant digits. The last column gives the tail bound for
$A_{\rm{in}}$ at the computed forward state, treated as exact and is rounded upward to three significant digits.}
\label{forwardTAB}
\begin{tabular}{@{}ccrrcc@{}}
\toprule
 & & \multicolumn{2}{c}{Root search time (s)} & & \\
\cmidrule(lr){3-4}
Mode $(\ell,n)$ & $(R,N)$ & Forward & Backward
 & $|\Omega_{\rm fwd}-\Omega_{\rm CF}|$ & Amplitude tail bound\\
\midrule
$(0,0)$ & $(80,46)$ & 7.64 & 7.08
 & $9.21\times10^{-32}$ & $1.30\times10^{-37}$\\
$(2,0)$ & $(20,37)$ & 6.22 & 5.81
 & $3.25\times10^{-36}$ & $7.16\times10^{-35}$\\
$(0,2)$ & $(30,70)$ & 8.44 & 8.46
 & $1.51\times10^{-28}$ & $9.06\times10^{-32}$\\
\bottomrule
\end{tabular}
\end{table}
The frequency differences in Table~\ref{forwardTAB} reflect errors
in both the forward search and the finite-depth continued fraction.
The amplitude bound addresses a separate question. It controls the
contribution from the part of the ray beyond $z_R$, conditional on
the computed state there. Sec.~\ref{certSEK} includes the
uncertainty in that state and isolates the corresponding zeros of
$A_{\rm{in}}$ using the horizon and infinity boundary conditions. An independent Chebyshev calculation converges more slowly for the second monopole overtone, $(\ell,n)=(0,2)$. The final increase in polynomial degree to $640$ changes the Chebyshev frequency by $4.62\times 10^{-9}$. The degree-$640$ value differs from the continued-fraction result by $1.04\times 10^{-10}$. At the settings in Table~\ref{forwardTAB}, backward matching took less time for the two fundamental modes. For the second monopole overtone, the forward and backward times differed by only $0.02$~s. To compare the amplitude bounds themselves, we evaluated them at each of the three endpoint heights $R\in\{20,30,40\}$. For the two fundamental modes, the ratio of the conventional terminal-state projection bound to the exponentially weighted bound
\eqref{EweightedGL} ranged from $1.73$ to $1.85$. For the more strongly damped second monopole overtone, it ranged from $1.05$ to $1.10$. The unweighted direct bound also exceeded the weighted bound near all three roots.

We next apply the first residual correction at fixed endpoint height $R$ and polynomial order $N$ to measure how much it improves the computed incoming amplitude. The correction in \eqref{scalarcorrectedERG} integrates the residual against the free solution determined by the endpoint data. Only the exponentially decaying term requires numerical quadrature. For the fundamental monopole, we evaluate both $A_N$ and $A_N^{[1]}$ at the same finite-depth continued-fraction frequency $\Omega_{\rm{CF}}$. Since $A_{\rm{in}}(\Omega_{\rm{CF}})$ can be nonzero, we use a finer numerical evaluation of this amplitude as the common reference $A_{\rm{ref}}$. Table~\ref{KorrekturTAB}
compares the two approximations with this reference. Refining the
reference calculation and the finite transport changed the results
by much less than the displayed discrepancies.
\begin{table}[htbp]
\centering\small
\caption{First residual correction for the fundamental scalar
monopole. Within each row, $A_N$ and $A_N^{[1]}$ use the same
forward endpoint state and truncation order. The two absolute
discrepancies are rounded to the nearest three significant digits.
The corrected tail bound from \eqref{scalarcorrectedERGbound}
treats the computed endpoint state as exact and is rounded upward
to three significant digits. The last column gives the rounded
ratio of the best uncorrected weighted bound to the corrected
bound.}
\label{KorrekturTAB}
\begin{tabular}{@{}ccccc@{}}
\toprule
$(R,N)$ & $|A_N-A_{\rm{ref}}|$ & $|A_N^{[1]}-A_{\rm{ref}}|$
        & Corrected tail bound & Bound ratio\\
\midrule
$(20,11)$ & $1.49\times10^{-10}$ & $2.70\times10^{-14}$
          & $6.79\times10^{-13}$ & $239$\\
$(30,17)$ & $3.32\times10^{-15}$ & $1.80\times10^{-19}$
          & $6.68\times10^{-18}$ & $539$\\
$(40,22)$ & $8.29\times10^{-20}$ & $2.02\times10^{-24}$
          & $9.54\times10^{-23}$ & $943$\\
\bottomrule
\end{tabular}
\end{table}
At $(R,N)=(40,22)$, adding the correction reduces the discrepancy
from the reference amplitude by a factor of about $4.1\times 10^4$.
At the same endpoint, the analytic tail bound decreases by a factor
of $943$. The corrected amplitude evaluations, including quadrature,
took approximately $0.63$, $0.68$ and $0.71$ seconds in order of
increasing $R$. Raising the quadrature precision from 40 to 55
decimal digits and refining the integration breakpoints changed the
correction by much less than the corresponding amplitude discrepancy. Further reductions in the analytic tail bound eventually cease to
improve agreement with the reference. For the $\ell=2$ fundamental
mode, the amplitude discrepancy remains near $6.16\times 10^{-37}$ at
both $R=30$ and $R=40$, while the corrected tail bounds at those
endpoints are $2.84\times 10^{-53}$ and $2.24\times 10^{-70}$,
respectively. For the second monopole overtone, the discrepancy
levels off near $4.4\times 10^{-34}$ even as the tail bound continues
to decrease. Sec.~\ref{certSEK} includes the finite-transport
and quadrature errors and bounds the actual reduction in amplitude
error at the exact rational frequency $c_{00}$. We also tested the correction in searches for zeros of the incoming amplitude. For the fundamental monopole at $(R,N)=(40,22)$, the correction reduced the absolute frequency difference from the continued-fraction result from $1.15\times 10^{-20}$ to
$2.80\times 10^{-25}$. The corrected search took $9.33$ seconds.
Extending the uncorrected search to $R=50$ gave a comparable
frequency difference of $2.77\times 10^{-25}$ in $6.17$ seconds. For the second monopole overtone at $(R,N)=(20,47)$, the correction reduced the frequency difference from $1.45\times 10^{-21}$ to $2.28\times 10^{-26}$ and the corrected search took $18.32$ seconds. The uncorrected search at $R=30$ took $8.44$ seconds and gave a smaller difference, as shown in Table~\ref{forwardTAB}. Thus, the correction improved both root estimates at fixed contour length. For these two modes, extending the contour gave comparable or better agreement with the continued fraction in less time.

\section{Isolation of nine scalar QNMs}\label{certSEK}

We locate the QNMs by counting zeros of the incoming amplitude. Let us fix $\ell$ and write $F(\Omega)=A_{\rm{in}}(\Omega)$. We continue the
unit ingoing horizon solution along the real exterior to $z=a$ and then
up the ray $z=a+is$ with $s\geq 0$. This path fixes the logarithm in
$x=z+\log{(z-1)}$ by continuation from its real value on $z>1$. Write $\Omega=p-iq$ with $p>0$ and let $\Delta x=X+iY$ be an upward ray increment. For $q<0$, $X\geq 0$ and $Y>0$ give $|e^{2i\Omega\Delta x}|=e^{-2(pY-qX)}\leq e^{-2pY}$. Together with the bound for $q\geq 0$, this gives locally uniform convergence of the outgoing Volterra series on each convex domain $p>0$, $q\rho_a<p$, where $\rho_a=1/(2\sqrt{a(a-1)})$. These domains contain the upper-right quadrant and exhaust the open right half-plane as $a$ increases. In the upper-right quadrant the outgoing exponential decays on every ray between the positive real and upward directions. To identify the outgoing Cauchy data, take two independent solutions $u$ with fixed data at a common exterior point and set $h=e^{i\Omega x}u$ for each. The forward Volterra estimate bounds $h$ uniformly in this angular sector, as in Sec.~\ref{latbanksSec}. On a connecting arc of radius $T$, the identity $(2i\Omega h-h_x)'=-v_s h$ for $P_0=1$ then bounds the change in $2i\Omega h-h_x$ by $O(T^{-1})$, since $v_s=O(T^{-2})$ and the arc length is $O(T)$. The limiting Wronskian of each test solution with the normalized outgoing wave is thus the same on both rays. The two Wronskians determine the outgoing Cauchy data, so the vertical-ray solution agrees with the physical solution in the upper-right quadrant. The identity theorem extends that agreement across the overlapping frequency domains. Since the horizon recurrence has no pole in this half-plane, $F$ is holomorphic there and represents the physical continuation on all nine disks. Each disk lies strictly to the right of the negative imaginary cut. The Wronskian of the horizon and outgoing solutions is
$2i\Omega F$ in the $x$ coordinate. Since $\Omega\neq 0$ on these disks,
a zero of $F$ makes the two normalized solutions proportional. It therefore imposes both quasinormal boundary conditions.

\subsection{Pointwise amplitude bounds and isolation of the nine frequencies}\label{certquad}

Table~\ref{centersTAB} specifies the centers in the dimensionless
frequency plane. The following theorem
gives the zero count for each listed disk.
\begin{table}[htbp]\centering\small
\caption{The displayed decimals are the exact rational centers
$c_{\ell n}$ in $\Omega=2M\omega$. Each index $n$ labels the nearby continued-fraction mode, as checked by the independent spectral calculation. Each open disk of radius $10^{-28}$ contains one simple zero for its $\ell$. The count of resonances between the disks remains open.}\label{centersTAB}
\begin{tabular}{ccrr}\toprule $\ell$ & $n$ & $\Re c_{\ell n}$ & $\Im c_{\ell n}$\\\midrule
0 & 0 & $0.220909878160839371750923012336$ & $-0.209791434173761917563478133711$\\
0 & 1 & $0.172233836672798344939925390787$ & $-0.696104893612920991050153640965$\\
0 & 2 & $0.151483871070351525940443288239$ & $-1.202157180071607028187312037419$\\
1 & 0 & $0.585872266534565417244491491108$ & $-0.195319977827156444311113978345$\\
1 & 1 & $0.528897301209665079267177324478$ & $-0.612514783118094246451411572602$\\
1 & 2 & $0.459078669862603343695496136573$ & $-1.080266850038214426940243559470$\\
2 & 0 & $0.967287744421425973455558870304$ & $-0.193517551956575725317307466702$\\
2 & 1 & $0.927701158039531126436544113024$ & $-0.591207873975925052419212578699$\\
2 & 2 & $0.861088108753151536213124505866$ & $-1.017116804308548974940009868965$\\
\bottomrule\end{tabular}\end{table}
\begin{theorem}\label{Neun}
For each pair $(\ell,n)$ in Table~\ref{centersTAB}, the open disk
$|\Omega-c_{\ell n}|<10^{-28}$ contains exactly one zero of the scalar
Schwarzschild incoming amplitude for that $\ell$, counted with
multiplicity. Its boundary contains no zero. Each of the nine zeros is
therefore a simple QNM.
\end{theorem}
\begin{proof}
Let us fix a center $c=c_{\ell n}$ and put $r=10^{-28}$, $\tau=10^{-12}$ 
and $d_{\rm{out}}=10^{-2}$. We enclose $F$ at $c$ and at $c\pm\tau$. A separate
upper bound for $|F|$ on the closed disk of radius $d_{\rm{out}}$ will control
the error in the centered difference and the Taylor remainder on the
circle of radius $r$. To enclose the horizon data, we set $w=1-z$, $\lambda=2i\Omega$ and $L_\ell=\ell(\ell+1)$. Substituting $h=z e^{\lambda(z-1)}\sum_{j\geq 0}s_jw^j$ into the radial equation gives $s_{-1}=0$, $s_0=1$ and
\begin{equation}\label{scalarhorrec}
j(j-\lambda)s_j=[j(j-1)-\lambda^2-L_\ell]s_{j-1}-\lambda(j-1-\lambda)s_{j-2},\qquad j\geq 1.
\end{equation}
At $z_0=3/2$, we enclose the coefficients through degree $N_H=220$,
checking that each divisor excludes zero. Moreover, we put $J=N_H+1$ and
$u=|\lambda|$. For $j\geq J>u$, upper bounds for the moduli of the
multipliers of $s_{j-1}$ and $s_{j-2}$ are, respectively,
\begin{equation}
A_*=\frac{1+(u^2+L)/J^2}{1-u/J},\qquad
B_*=\frac{u/J+(u^2+L)/J^2}{1-u/J}.
\end{equation}
Let us take $\rho=0.9$ and choose $C$ to bound $|s_j|\rho^j$ for
$j\in\{J-2,J-1\}$. The inequality $A_*\rho+B_*\rho^2<1$ then
gives $|s_j|\rho^j\leq C$ for all $j\geq J$ by induction. Truncating the horizon Frobenius series after degree $N_H=220$ leaves the tail $T_J(w)=\sum_{j=J}^{\infty}s_jw^j$, with $J=N_H+1=221$. At $z_0=3/2$ we have $w_0=1-z_0=-1/2$. Putting $t=|w_0|/\rho<1$ and using $|s_j|\leq C\rho^{-j}$ gives
\begin{equation}
|T_J(w_0)|\leq 
C\sum_{j=J}^{\infty}t^j=\frac{Ct^J}{1-t}.
\end{equation}
Differentiating the tail with respect to $w$ gives
\begin{equation}
|T_J'(w_0)|\leq
\frac{C}{\rho}\sum_{j=J}^{\infty}j t^{j-1}=\frac{C}{\rho}t^{J-1}\left(\frac{J}{1-t}+\frac{t}{(1-t)^2}\right).
\end{equation}
Applying the gauge factor $ze^{\lambda(z-1)}$ and differentiating the product  with $\dd w/\dd z=-1$ gives enclosures for $h$ and $v=h_x=fh_z$. We transport these data to $z_R=a+iR$ using the system
\begin{equation}\label{fos}
\frac{\dd}{\dd z}\binom h v =
\begin{pmatrix}0&1/f\\v_s&\lambda/f\end{pmatrix}\binom h v .
\end{equation}
At each step, we compute both columns of the local fundamental matrix
normalized to the identity at the step origin $\zeta$. The first
component of each column satisfies
\begin{equation}
 z^2(z-1)h''+(z-\lambda z^3)h'-(L_\ell z+1)h=0,
\end{equation}
where primes denote $z$ derivatives. Its polynomial coefficients give
a finite recurrence for the Taylor coefficients, which we evaluate
through degree $d=96$. For a step $\Delta$, choose a radius
$s_z<\min(|\zeta|,|\zeta-1|)$ with $\theta=|\Delta|/s_z<1$. On this
disk, upper bounds for $|1/f|$, $|v_s|$ and the induced infinity norm
of the system matrix are, respectively,
\begin{equation}
B=1+\frac1{|\zeta-1|-s_z},\qquad
U_*=\frac{L_\ell}{(|\zeta|-s_z)^2}+\frac1{(|\zeta|-s_z)^3},\qquad
K=\max(B,U_*+2|\Omega|B).
\end{equation}
Gronwall's inequality along radii bounds the fundamental matrix by $e^{Ks_z}$. For an initial vector of infinity norm at most one, Cauchy's formula bounds the Taylor remainders for the first component and its derivative by
\begin{equation}
E_h=e^{Ks_z}\frac{\theta^{d+1}}{1-\theta},\qquad
E_{h'}=\frac{e^{Ks_z}}{s_z}\theta^d\left(\frac{d+1}{1-\theta}+\frac{\theta}{(1-\theta)^2}\right).
\end{equation}
The corresponding remainder for $v$ is at most
$|f(\zeta+\Delta)|E_{h'}$. At each step, we apply the enclosed
polynomial matrix to the input component disks, multiply the
remainders by an upper bound for the full input-state norm and
include the displacement caused by rounding the new center. We
accept a step proposed by the adaptive mesh only when it satisfies
the disk tests above. The resulting enclosure of $(h_R,h_{x,R})$
thus includes the arithmetic and truncation errors from every step. At the center frequency, we use this enclosed state in the corrected
functional \eqref{scalarcorrectedERG}. The exact antiderivative gives
an enclosure for $I_0$. To evaluate $I_e$, we put $z(t)=z_R+it$,
$m=N+2$ and
\begin{equation}
E(t)=\exp\left\{\lambda\left[it+\log{\frac{z(t)-1}{z_R-1}}\right]\right\},\qquad
g_j(t)=E(t)z^{-j}(t).
\end{equation}
The argument of the logarithm remains in the right half-plane for
$t\geq 0$ and the logarithm vanishes at $t=0$. Since $\dd z=i\dd t$,
the integrand for $I_e$ is $i(c_Ng_m+d_Ng_{m+1})$. Equating powers
in the differential equation $z(z-1)g_j'=[-2\Omega z^2-ij(z-1)]g_j$ 
gives the Taylor coefficients on each quadrature panel. Here, the prime
denotes differentiation in $t$. Let us write $\Omega=p-iq$ where $p,q>0$.
With $y=R+t$ and $d_a=a-1$, differentiation of the phase gives
\begin{equation}
\frac{\dd}{\dd t}\log|E(t)|=-2p-2\frac{p d_a-qy}{d_a^2+y^2}
\leq -2p+\frac{2q}{R}.
\end{equation}
We check that $\mu=2p-2q/R>0$. Since $E(0)=1$, it follows that
$|E(t)|\leq e^{-\mu t}$. All subsequent decay estimates use a positive lower endpoint for $\mu$. Let us consider a panel centered at $t_0$ with half-width $b$. Let $d_0,d_1$ be lower bounds for $|z(t_0)|$ and $|z(t_0)-1|$. Moreover, we choose a complex radius $s_t$ with $b<s_t<\min(d_0,d_1)$. The absolutely
convergent local logarithm series bounds the modulus of the integrand
on $|t-t_0|=s_t$ by
\begin{equation}
M_{s_t}=e^{-\mu t_0+2|\Omega|[s_t-\log(1-s_t/d_1)]}\left[\frac{|c_N|}{(d_0-s_t)^m}+\frac{|d_N|}{(d_0-s_t)^{m+1}}\right].
\end{equation}
Odd Taylor terms integrate to zero over the panel. If $k$ is the first
omitted even index, Cauchy's estimate and summation of the remaining
even powers give the panel error bound $[2bM_{s_t}(b/s_t)^k]/\{(k+1)[1-(b/s_t)^2]\}$. Let $T$ be the right endpoint of the last quadrature panel. For
$t\geq T$, the inequality $|z(t)|\geq R+t\ge R+T$ gives
$|g_j(t)|\leq e^{-\mu t}(R+T)^{-j}$. The tail of $I_e$ therefore satisfies
\begin{equation}
\left|\int_T^\infty i\left[c_Ng_m(t)+d_Ng_{m+1}(t)\right]~\dd t\right|\leq \frac{e^{-\mu T}}{\mu}\left[\frac{|c_N|}{(R+T)^m}+\frac{|d_N|}{(R+T)^{m+1}}\right].
\end{equation}
Enlarging the interval quadrature sum by this tail bound and the
panel remainder bounds gives an enclosure for $I_e$. We now insert the enclosures of $I_0$, $I_e$ and $(h_R,h_{x,R})$ into the corrected functional and add the remaining amplitude error from \eqref{scalarcorrectedERGbound}. For this last step we use the elementary majorant
\begin{equation}
I_R\leq M_{\rm elem}(R)
=\frac{|c_N|}{(N+1)R^{N+1}}+\frac{|d_N|}{(N+2)R^{N+2}}.
\end{equation}
It follows by integrating the two inverse powers in the residual and
using $|a+is|\geq s$. We take $F_R$ to be an outward upper endpoint
for $M_{\rm{elem}}(R)$ evaluated with the enclosed coefficients.
We also use $V_R\leq L/R+1/(2R^2)$. On the damping ray, the kernel
satisfies $|K|\leq 1/|\Omega|\leq k_{\rm{tail}}$ with
$k_{\rm{tail}}=1/\max(p,q)$. For $x=k_{\rm{tail}}V_R<1$ we bound
$e^x-1$ by $x/(1-x)$. Upper bounds for numerator moduli and lower
bounds for denominator moduli and positive damping margins then give
a rectangle containing $F(c)$. At $c\pm\tau$, we enclose the same
function using the uncorrected functional and its full tail bound. It remains to control $F$ between these three point evaluations. Let us write $\mathbb{D}_{\rm{out}}(c)=\{\Omega\mid |\Omega-c|\leq d_{\rm{out}}\}$ and let
$\mathcal{Q}_{\rm{out}}(c)$ be the circumscribed square with sides parallel to
the coordinate axes. We seek a uniform upper bound $M_{\rm{out}}$ for $|F|$
on the disk. The extrema of $p$ and $q$ on the square enclose
the components of $\lambda$ and give lower bounds for
$|j-\lambda|$ in the horizon recurrence. For the numerators we use
the disk bound $|\lambda|\leq 2(|c|+d_{\rm{out}})$. We majorize the recurrence
through degree $64$ and bound the remaining terms and their derivatives
geometrically. Let $\mathsf{A}(z,\Omega)$ denote the coefficient matrix of the
first-order system \eqref{fos}. On the real segment $z_0\leq z\leq a$,
we have $f(z)>0$ and $v_s(z)\geq 0$. Thus, for $|\Omega-c|\leq d_{\rm{out}}$,
the maximum absolute row sum satisfies $\|\mathsf{A}(z,\Omega)\|_\infty
\leq v_s(z)+\max\{1,2(|c|+d_{\rm{out}})\}/f(z)$. Integrating this bound and using $x'(z)=1/f(z)$ and $v_s(z)=L/z^2+1/z^3$ gives
\begin{equation}
\int_{z_0}^{a}\|\mathsf{A}(z,\Omega)\|_\infty~\dd z\leq \max\{1,2(|c|+d_{\rm{out}})\}[x(a)-x(z_0)]+L_\ell\left(\frac{1}{z_0}-\frac{1}{a}\right)+\frac{1}{2}\left(\frac{1}{z_0^2}-\frac{1}{a^2}\right).
\end{equation}
Let $H_a$ and $V_a$ denote the resulting bounds for $|h(a)|$ and
$|h_x(a)|$ on the frequency disk. On the square, we check $q_{\max}^2<4p_{\min}^2a(a-1)$, which implies $|e^{2i\Omega\Delta x}|\leq 1$ for forward increments on the vertical ray. The second monopole overtone has the smallest damping margin. At $a=5$, $p-q\rho_5>0.0170$ at its center and $p_{\min}-q_{\max}\rho_5>0.0059$ on the square containing the outer disk of radius $10^{-2}$. At $a=4$ the test fails even at the center. On the disk, we also have $|\Omega|\geq |c|-d_{\rm{out}}>0$, so the kernel satisfies $|K|\leq k_*=1/(|c|-d_{\rm{out}})$. The forward Volterra estimate and the limit $h\to F$ on the ray now give
\begin{equation}
|F(\Omega)|\leq
(H_a+k_*V_a)\exp\left[k_*\left(\frac{\pi L}{2a}+\frac{1}{a^2}\right)\right]
\end{equation}
for $\Omega\in\mathbb{D}_{\rm{out}}(c)$. We take $M_{\rm{out}}$ to be the ceiling of an outward upper bound for this expression, using $\pi<22/7$ and explicit positive-series bounds for the exponential and logarithm. Each closed outer disk avoids
the horizon poles and the zero-frequency threshold. Let $b_1$ be the midpoint of the rectangle enclosing the centered difference $[F(c+\tau)-F(c-\tau)]/(2\tau)$ and let $\epsilon_b$ bound the distance to its farthest corner. The even Taylor terms cancel in the difference. Bounding the remaining odd terms of degree at least three by Cauchy's estimate on the outer disk gives
\begin{equation}
|F'(c)-b_1|\leq\epsilon_1,\qquad
\epsilon_1=\epsilon_b+\frac{M_{\rm{out}}\tau^2}{d_{\rm{out}}(d_{\rm{out}}^2-\tau^2)}.
\end{equation}
Let $U_0$ be an upper bound for the modulus over the rectangle enclosing
$F(c)$. On $|\Omega-c|=r$, the Taylor terms of degree two and higher sum to at most $M_{\rm{out}} r^2/[d_{\rm{out}}(d_{\rm{out}}-r)]$ in modulus. It therefore suffices to verify
\begin{equation}\label{certtest}
U=U_0+\epsilon_1 r+\frac{M_{\rm{out}}r^2}{d_{\rm{out}}(d_{\rm{out}}-r)}<|b_1|r .
\end{equation}
Table~\ref{RoucheTAB} gives an outward upper bound for the left-hand
side and a lower bound for the right-hand side in each of the nine
comparisons. We repeated the nine finite comparisons in exact rational arithmetic using the unrounded enclosure endpoints. On the entire circle we thus have
$|F(\Omega)-b_1(\Omega-c)|\leq U<|b_1(\Omega-c)|$. This excludes a
boundary zero. By Rouch\'e's theorem, $F$ has the same number of
interior zeros, counted with multiplicity, as $b_1(\Omega-c)$. That number is one.
\end{proof}
\begin{table}[htbp]\centering\small
\caption{Settings and directed bounds for the Rouch\'e test
\eqref{certtest}. The ray starts at $a$, its terminal height is
$R$ and $N$ is the inverse-power truncation order. The integer
$M_{\rm{out}}$ bounds $|F|$ on the closed outer disk. The last two columns
give an upper bound for $10^{28}U$ and a lower bound for
$10^{28}|b_1|r$, respectively.}\label{RoucheTAB}
\begin{tabular}{ccccrrr}\toprule $\ell$ & $n$ & $a$ & $(R,N)$ & $M_{\rm{out}}$ & upper & lower\\\midrule
0 & 0 & 1.5 & $(80,46)$ & 62 & 0.020 & 7.228\\
0 & 1 & 3 & $(72,80)$ & 46499 & 0.519 & 8.177\\
0 & 2 & 5 & $(30,70)$ & 28434948837 & 0.413 & 9.002\\
1 & 0 & 1.5 & $(65,72)$ & 3103 & 0.027 & 5.761\\
1 & 1 & 1.5 & $(55,75)$ & 6935 & 0.014 & 4.173\\
1 & 2 & 2 & $(50,78)$ & 1038379 & 0.052 & 4.895\\
2 & 0 & 1.5 & $(24,44)$ & 147777 & 0.026 & 4.639\\
2 & 1 & 1.5 & $(48,70)$ & 290166 & 0.013 & 2.264\\
2 & 2 & 1.5 & $(50,75)$ & 704698 & 0.005 & 2.050\\
\bottomrule\end{tabular}\end{table}

\subsection{The incoming amplitude and its derivative on larger disks}

We now enlarge each frequency disk and show that it contains no
further zero of the same amplitude. To do so, we enclose both $F$ and its
complex derivative on the concentric disk of radius $s=10^{-4}$.
Derivatives are taken with respect to $\Omega$ at fixed $M$ and
$\ell$. In physical units, $\partial_\omega A_{\rm{in}}=2M\partial_\Omega A_{\rm{in}}$.

\begin{theorem}\label{breit}
For each center $c$ in Table~\ref{centersTAB}, the closed disk
$|\Omega-c|\leq s=10^{-4}$ contains precisely the simple zero of
Theorem~\ref{Neun}. The closed annulus $r\leq|\Omega-c|\leq s$ with
$r=10^{-28}$ contains no zero. Throughout all nine disks, $|F'(\Omega)|>2.04879$.
\end{theorem}
\begin{proof}
We fix $c$ and retain the outer radius $d_{\rm{out}}=10^{-2}$ and its amplitude
bound $M_{\rm{out}}$ from Table~\ref{RoucheTAB}. Scale the frequency disk by
writing $G(t)=F(c+st)$ and $T=d_{\rm{out}}/s=100$. We enclose $G$ at the nine
real nodes $t_j=j/4$ with $-4\leq j\leq 4$. The value at $j=0$ has already
been enclosed in the proof of Theorem~\ref{Neun}. For the eight other
nodes we use the uncorrected scalar functional with its full tail bound. Let $P(t)=\sum_{k=0}^8 p_kt^k$ interpolate the exact sample values. The Lagrange cardinal polynomials have rational coefficients, so applying them to the nine sample rectangles gives a rectangle $B_k$ containing each $p_k$. To control the interpolant between the nodes and off the real axis, we put $Q(t)=\prod_{j=-4}^{4}(t-t_j)=\sum_k q_kt^k$. The residue theorem on $|\xi|=T$ gives
\begin{equation}
G(t)-P(t)=Q(t)J(t),\qquad
J(t)=\frac{1}{2\pi i}\oint_{|\xi|=T}\frac{G(\xi)}{Q(\xi)(\xi-t)}~\dd\xi.
\end{equation}
The identity at a node follows by continuity. Pairing the nodes
$t_j$ and $-t_j$ gives the lower bound
\begin{equation}
|Q(\xi)|\geq m_Q=T\prod_{j=1}^4\left(T^2-\frac{j^2}{16}\right)
\end{equation}
with $|\xi|=T$. Throughout $|t|\leq 1$, we have $|\xi-t|\geq T-1$ on the contour. Bounding the integral and its derivative therefore yields
\begin{equation}
|J(t)|\leq J_0=\frac{TM_{\rm{out}}}{m_Q(T-1)},\qquad
|J'(t)|\leq J_1=\frac{J_0}{T-1}.
\end{equation}
Let us set $Q_0=\sum_k|q_k|$, $Q_1=\sum_k k|q_k|$ and
$b=\operatorname{mid}(B_1)/s$. Differentiating $G=P+QJ$ and using
$G'(t)=sF'(c+st)$ gives
\begin{equation}
|F'(c+w)-b|\leq e,\qquad 
|w|\leq s,\qquad
se=\operatorname{rad}(B_1)+\sum_{k=2}^8 k\sup_{v\in B_k}|v|+Q_1J_0+Q_0J_1 .
\end{equation}
Here, the radius of a rectangle is the distance from its midpoint to
its farthest corner. Integrating $F'-b$ along the segment from $c$
to $c+w$ gives the corresponding amplitude enclosure
\begin{equation}\label{anchaffineUGL}
|F(c+w)-F(c)-bw|\leq e|w|,\qquad 
|w|\leq s.
\end{equation}
The derivative enclosure is centered at the complex number $b$ and
the amplitude enclosure at $F(c)+bw$. Inserting the computed rectangle
for $F(c)$ in the latter gives a numerical enclosure for each $w$
that keeps the complex phase of the linear term. For each mode, the exact rational comparisons give $e<|b|$ and $U_0<(|b|-e)r$, where $U_0$ bounds $|F(c)|$. Hence, for $r\leq |w|\leq s$ we have $|F(c+w)-bw|\leq U_0+e|w|<|b||w|$ and $|F(c+w)|\geq(|b|-e)|w|-U_0>0$. The second inequality excludes zeros throughout the closed annulus. The first also gives the Rouch\'e comparison with $bw$ on every circle in the annulus. Thus, the simple zero found in Theorem~\ref{Neun} is the only zero in the closed disk of radius $s$. The same derivative bound controls the separation of amplitude values.
For $|w_1|,|w_2|\leq s$, integration along the segment joining them gives $|F(c+w_1)-F(c+w_2)|\geq (|b|-e)|w_1-w_2|$. In particular, $F$ is injective on the closed disk. The map $\Omega\mapsto\Omega-F(\Omega)/b$ has Lipschitz constant at most $e/|b|$ and its displacement at the center is at most $U_0/|b|$. For either $d=r$ or $d=s$, the inequality
$U_0/|b|+(e/|b|)d<d$ shows that this map takes the closed disk of
radius $d$ into its interior. Using the unrounded enclosures and
directed bounds for square roots, the rational comparisons give
$e/|b|<0.001855$ and $|F'|\geq|b|-e>2.04879$ for all nine modes. Table~\ref{wideTAB} gives the corresponding bounds after rounding
for display.
\end{proof}
\begin{table}[htbp]
\caption{Uniform bounds on $|\Omega-c_{\ell n}|\leq s=10^{-4}$.
The displayed disk $|F'-b_*|\le e_*$ includes the rounding of its
center. Using the unrounded $b$, the column $D_-$ gives a lower
bound for $\inf|F'|$ and $F_+$ gives an upper bound for
$10^4\sup|F|$. The columns $L_r$ and $L_s$ give lower bounds for
the minimum of $|F|$ on the circles of radii $r$ and $s$, in units
of $10^{-28}$ and $10^{-4}$, respectively. For $L_r$ we take the
larger of the lower bounds from \eqref{certtest} and
\eqref{anchaffineUGL}.}\label{wideTAB}
\centering\small
\begin{tabular}{ccrrrrrrr}\toprule
$\ell$&$n$&$\Re{b}_*$&$\Im{b}_*$&$e_*$&$D_-$&$F_+$&$L_r$&$L_s$\\\midrule
0&0&5.7536&4.3754&0.00617&7.222&7.235&7.208&7.222\\
0&1&8.0071&1.6586&0.00812&8.168&8.186&7.658&8.168\\
0&2&8.9291&1.1457&0.01672&8.985&9.020&8.589&8.985\\
1&0&$-2.6137$&5.1346&0.00594&5.755&5.768&5.734&5.755\\
1&1&2.0535&3.6338&0.00445&4.169&4.179&4.160&4.169\\
1&2&4.2703&2.3931&0.00571&4.889&4.901&4.843&4.889\\
2&0&$-4.0517$&$-2.2612$&0.00521&4.634&4.646&4.614&4.634\\
2&1&$-1.7665$&1.4168&0.00232&2.262&2.267&2.252&2.262\\
2&2&$-0.0016$&2.0510&0.00225&2.048&2.054&2.046&2.048\\
\bottomrule\end{tabular}
\end{table}
For the fundamental monopole, Table~\ref{wideTAB} gives
$|F'-(5.7536+4.3754i)|\leq 0.00617$ throughout the disk of radius $s$.
On the inner and outer circles, $|F|$ is at least
$7.208\times 10^{-28}$ and $7.222\times 10^{-4}$, respectively.
At any of the nine simple zeros $\Omega_*$, the residue of $1/F$ is
$1/F'(\Omega_*)$. Since the derivative disk $|F'-b_*|\le e_*$ excludes the origin, its image under inversion is the disk with center $\overline{b}_*/(|b_*|^2-e_*^2)$ and radius
$e_*/(|b_*|^2-e_*^2)$. This gives an enclosure for the residue.
To obtain the residue of the radial Green function one must also
include its normalized numerator and the Wronskian factor
$2i\Omega_*$.

At the exact rational center $c_{00}$, we can measure how much the
first residual correction reduces the error in the incoming amplitude
while the endpoint and polynomial order remain fixed. For
$(R,N)=(20,11),(30,17),(40,22)$, we enclose the uncorrected functional
$A_N$ and the corrected functional $A_N^{[1]}$. The computation at
$(80,46)$ provides a common enclosure of $F(c_{00})$. Subtracting this
enclosure from each functional enclosure gives two rectangles
containing the complex errors. The shortest and longest distances
from the origin to each rectangle bound the corresponding error modulus. In each case, the corrected-error rectangle has positive distance from
the origin, so outward interval division gives the following bounds
for the ratio of the actual errors at $c_{00}$, i.e.
\[
 \frac{|F(c_{00})-A_N|}{|F(c_{00})-A_N^{[1]}|}\;\in \begin{cases}
 (5522.68,5522.69),    & (R,N)=(20,11),\\
 (18487.00,18487.01),  & (R,N)=(30,17),\\
 (41004.44,41004.45),  & (R,N)=(40,22).
 \end{cases}
\]
Table~\ref{KorrekturTAB} gives a separate comparison at the
finite-depth continued-fraction frequency. For the same three settings,
the ratios of the uncorrected and corrected analytic tail bounds there
were $239$, $539$ and $943$.

\section{The negative imaginary axis, the static threshold and the change of rank at infinity}\label{exceptSEC}

The nine frequency disks considered above lie in $\Re{\Omega}>0$.
On the negative imaginary axis, the incoming amplitude has two
lateral continuations and the unit ingoing horizon normalization
becomes singular at $\Omega=-im/2$ for $m\in\mathbb{N}$. We first
identify the horizon solution selected by continuation at these
frequencies and show that the first normalization pole, at
$\Omega=-i/2$, cancels in the monopole radial Green function on both banks
of the cut. Near the static threshold, we exclude monopole
resonances throughout the punctured lower half-disk
$0<|\Omega|\leq 2^{-10}$, $\Im{\Omega}\leq 0$, including both lateral
limits on the cut. Finally, we examine the point at infinity for the general CHE with $\alpha=0$. If $\delta\neq 0$, infinity remains an irregular singular
point. If $\delta=0$, the equation reduces to the Gauss hypergeometric
equation.

\subsection{The ingoing horizon solution at resonant frequencies}\label{hphysical}

For every real $L_\ell\geq 0$, the unit-normalized ingoing horizon solution
$u_H$ has a simple pole at each frequency $\Omega_m=-im/2$ with $m\in\mathbb{N}$. To identify the horizon solution selected by
continuation at $\Omega_m$, we examine the Frobenius recurrence at
$\lambda=2i\Omega=m$. At $\lambda=m$, the divisors $j(j-m)$ in the horizon recurrence \eqref{scalarhorrec} are nonzero for $1\leq j<m$.
Starting from $s_{-1}=0$ and $s_0=1$, the recurrence therefore
determines all coefficients through $s_{m-1}$. At $j=m$, the
divisor vanishes, so compatibility requires the right-hand side
of \eqref{scalarhorrec} to vanish as well. If this compatibility condition held, the vector $(s_0,\ldots,s_{m-1})^{\mathsf{T}}$ would lie in the kernel of the real tridiagonal matrix $T$ with entries
\begin{align}
T_{kk}&=m^2+L_\ell-k(k+1),    &&0\le k\le m-1,\nonumber\\
T_{k,k+1}&=-(k+1)(m-k-1),     &&0\le k\le m-2,\nonumber\\
T_{k,k-1}&=-m(m-k),           &&1\le k\le m-1.
\end{align}
In column $k$, the diagonal entry exceeds the sum of the moduli of
the off-diagonal entries by $L_\ell+m-k>0$. Thus, $T$ is strictly
diagonally dominant by columns and hence nonsingular. Since $s_0=1$,
the coefficient vector is nonzero, so compatibility fails. The
numerator defining $s_m$ is therefore nonzero at $\lambda=m$, while
its denominator $m(m-\lambda)$ has a simple zero. It follows that
$s_m$ has a simple pole. All subsequent divisors $j(j-\lambda)$ are nonzero at $\lambda=m$. Hence, multiplication by $m-\lambda$ removes the pole from
every coefficient. At resonance, the resulting series has its first
nonzero coefficient at degree $m$. The geometric majorant for the
horizon recurrence gives locally uniform convergence of the
regularized series and its spatial derivative. On the chosen spatial
branch, the limit $\widehat{u}_{H,m}=\lim_{\Omega\to\Omega_m}(m-2i\Omega)u_H$ therefore exists and is a nonzero solution. It spans the horizon line selected by continuation from nonresonant frequencies. For the numerical evaluation, we remove the vanishing divisor
directly in the recurrence. Let us fix $m$ and let $\lambda$ vary in a
neighborhood of $m$ containing no other positive integer. With
$s_{-1}=0$, we write the recurrence numerator as $K_j(a,b)=[j(j-1)-\lambda^2-L_\ell]a-\lambda(j-1-\lambda)b$. For $0\leq j<m$, we set $g_j=(m-\lambda)s_j$. At $j=m$, cancellation of the factor $m-\lambda$ gives a formula that can be evaluated throughout the neighborhood, including at its center, i.e. $g_m=K_m(s_{m-1},s_{m-2})/m$. For $j>m$, the regularized coefficients satisfy
$g_j=K_j(g_{j-1},g_{j-2})/[j(j-\lambda)]$. We truncate the series after degree $220$ and use the geometric majorant to bound the omitted terms in both the series and its derivative. Applying the gauge factor $ze^{\lambda(z-1)}$ then
gives enclosures for $\widehat{h}=(m-\lambda)e^{i\Omega x}u_H$ and its derivative $\widehat{h}_x$. For each $m\in\{1,2,3\}$ and $\ell\in\{0,1,2\}$, we evaluate $(\widehat{h},\widehat{h}_x)$ at $z=3/2$ by outward-rounded interval
arithmetic over the closed square $|\Re{\lambda}-m|\leq 2^{-10}$, $|\Im{\lambda}|\leq 2^{-10}$. In all nine cases, the resulting enclosure gives
$|\widehat{h}|>0.9775$ throughout the square, including at $\lambda=m$. Multiplying the regularized horizon solution by a nonvanishing
holomorphic factor multiplies both the numerator of the radial
Green function and its Wronskian denominator by that factor, which
cancels in their quotient. To evaluate the Wronskian on the negative
imaginary axis, we must also specify how the outgoing solution at
infinity is continued to each bank of the cut.

\subsection{The incoming amplitude on the two banks of the negative imaginary axis}\label{latbanksSec}

Let $F_+$ and $F_-$ denote the continuations of the incoming amplitude
to the negative imaginary axis from $\Re{\Omega}>0$ and $\Re{\Omega}<0$,
respectively. The branch cut and the associated lateral limits of the
Schwarzschild Green function are classical \cite{CasalsOttewillCut}.
Here, we determine which spatial contour gives each lateral amplitude.
For the scalar monopole, we then compute the jump at $\Omega=-i/4$
and examine how the first pole of the horizon normalization enters
the Green function at $\Omega=-i/2$. To identify the two contours, we start at $\Omega=i\sigma_0$ with $\sigma_0>0$, where the outgoing solution decays along the positive real spatial ray. Let $\sigma=+1$ denote the right bank and
$\sigma=-1$ the left bank. As the frequency approaches the cut, we rotate the spatial ray through the angle $\theta_\sigma(\tau)$ according to $\Omega_\sigma(\tau)=\sigma_0 e^{i(\pi/2-\sigma\pi\tau)}$ with $\theta_\sigma(\tau)=\sigma\pi\tau$ and $0\leq\tau\leq 1$. Along either deformation, $\Im{(\Omega_\sigma(\tau)e^{i\theta_\sigma(\tau)})}=\sigma_0$.
The outgoing exponential therefore continues to decay and the
strict damping condition persists on overlapping neighborhoods in
frequency and angle. Let us choose an inner circle enclosing the finite singularities $0$ and $1$. On each compact angular subinterval, the logarithmic term in $x=z+\log{(z-1)}$ contributes $O(|\Omega|/|z|)$ to the radial phase
derivative. The continued horizon data are bounded on the
corresponding arc of the inner circle. On the exterior sector, the
forward Volterra equation then bounds $h$ uniformly, since the
integral of $|v_s(z)|~|\dd z|$ along a ray beyond radius $R$ is
$O(R^{-1})$. By \eqref{scalarresGL}, the residual is
$O(T^{-N-2})$ on an arc of radius $T$. The arc has length $O(T)$,
so its contribution to the residual identity is $O(T^{-N-1})$.
Letting $T\to\infty$ shows that the limiting coefficient is
independent of the ray direction within each overlap. Following
the overlaps from $\tau=0$ to $\tau=1$ identifies the upper spatial
bypass with $F_+$ and the lower bypass with $F_-$. At a horizon
pole, the same argument applies to the nonzero regularized horizon
solution constructed in Sec.~\ref{hphysical}. For the computation, we deform each bypass to a contour with a horizontal tail. We transport the horizon state from $3/2$ to $3/2+2\sigma i$ and then to $z_R=-R+2\sigma i$. Beyond this
point we follow $z(t)=z_R-t$ with $t\geq 0$. Along the entire contour
we continue $\log{(z-1)}$ from its real value on the exterior. If we write $\nu=2i\Omega$, we obtain
\begin{equation}
\frac{\dd}{\dd t}\Re[\nu x(z(t))]=\Re{\left[-\nu\left(1+\frac{1}{z(t)-1}\right)\right]}\leq 
-\Re{\nu}+\frac{|\nu|}{R+1}.
\end{equation}
The upper bound is strictly negative throughout both frequency
squares considered below. Hence, the exponential in the forward
Volterra kernel has modulus at most one. Moreover,
$|z(t)|\geq R+t$ and $|\dd z/\dd t|=1$. We put
\begin{equation}
b_H=\frac{h_{x,R}}{\nu},\qquad 
a_H=h_R-b_H,\qquad
k=\frac{1}{|\Omega|},\qquad 
V=\frac{L_\ell}{R}+\frac{1}{2R^2}.
\end{equation}
Gronwall's inequality and the scalar residual identity \eqref{scalaridentityGL} then give
\begin{equation}
|F_\sigma-A_N|\leq 
\frac{(|a_H|+|b_H|)e^{kV}}{2|\Omega|}\left(\frac{|c_N|}{(N+1)R^{N+1}}+\frac{|d_N|}{(N+2)R^{N+2}}\right).
\end{equation}
The same estimate holds when the horizon state and its amplitude are regularized by the same factor. In the interval calculation, we use $k\leq 1/(-\Im{\Omega})$ and after checking $kV<1$, bound $e^{kV}$ by $(1-kV)^{-1}$. To pass from an amplitude estimate to a statement about the Green
function, we also need the outgoing solution to depend holomorphically on $\Omega$ at fixed exterior radius. On the horizontal tail, we write $m_\sigma=e^{-i\Omega x}u_{+,\sigma}$. Its normalization at infinity gives the Volterra equation
\begin{equation}
m_\sigma(z)=1+\int_z^{\infty_\sigma}\frac{e^{\nu[x(\zeta)-x(z)]}-1}{\nu}v_s(\zeta)m_\sigma(\zeta)~\dd\zeta,
\end{equation}
where the path to $\infty_\sigma$ follows the horizontal ray.
Each closed test square lies in an open neighborhood that excludes
$\Omega=0$ and preserves strict damping. There the kernel satisfies
$|K|\leq 1/|\Omega|$ and the potential satisfies $\int_{z_R}^{\infty_\sigma}|v_s(\zeta)|~|\dd\zeta|\leq V$. The ordered Neumann integrals converge locally uniformly in $\Omega$, as does the integral for $m_{\sigma,x}$ obtained by differentiating the kernel. Transport along a finite path therefore gives holomorphic Cauchy data at any fixed exterior radius. The
condition $m_\sigma\to 1$ ensures that the outgoing solution is
nonzero. To identify it on successive overlapping sectors, we apply
the contour deformation above to two independent test solutions
with fixed Cauchy data at an ordinary exterior point. Their
Wronskians with the outgoing solution agree on each overlap and
uniquely determine its Cauchy data there. Thus, each lateral
amplitude is holomorphic wherever its horizon normalization is
holomorphic. On the cut, conjugation interchanges the two spatial
contours and gives conjugate lateral values. At the first horizon resonance, $\Omega=-i/2$ and $\nu=1$. Let us define the regularized amplitude by $G_\sigma=(1-\nu)F_\sigma$. The first two coefficients of the regularized horizon series are $1-\nu$ and $-\nu^2-L_\ell$. From $j=2$ onward, the recurrence divisors
remain nonzero near $\nu=1$ and the geometric Frobenius majorant
gives local uniform convergence. At resonance the regularized
solution consequently satisfies $\widehat{h}(-i/2,z)=(1+L_\ell)(z-1)+O((z-1)^2)$ as $z\to 1$. It spans the horizon line selected by meromorphic continuation. The identity $\widehat{h}(-i/2,z)=(1+L_\ell)e^{x-1}h(+i/2,z)$ provides an independent check of its normalization. For the scalar monopole we use $R=80$, $N=34$ and Taylor degree $96$. Table~\ref{Lat_ampTAB} gives the pointwise enclosures
obtained by interval transport and the tail estimate. At both
frequencies, conjugation determines the left-bank value from the
right-bank value. In particular, the jump at $\Omega=-i/4$ is purely imaginary and nonzero.
\begin{table}[htbp]
\centering\small
\caption{Scalar monopole amplitudes at two points on the negative
imaginary axis. The subscripts $+$ and $-$ denote the right and
left banks. At $\Omega=-i/2$ the entries refer to the regularized
amplitude $G_+=(1-2i\Omega)F_+$, understood by holomorphic
extension. The lower and upper endpoints are rounded outward.
The jump uses the unrounded enclosures of the two lateral values.}
\label{Lat_ampTAB}
\begin{tabular}{@{}clrr@{}}
\toprule
$\Omega$ & Quantity & Lower endpoint & Upper endpoint\\
\midrule
$-i/4$ & $\Re{F}_+$       & $-1.245550791848573$ & $-1.245550791848572$\\
       & $\Im{F}_+$       & $-2.981455089107666$ & $-2.981455089107665$\\
       & $\Im{(F_+-F_-)}$  & $-5.962910178215331$ & $-5.962910178215330$\\
\addlinespace
$-i/2$ & $\Re{G}_+$       & $\phantom{-}0.770574815583512$
                        & $\phantom{-}0.770574815583513$\\
       & $\Im{G}_+$       & $-0.702877121228276$ & $-0.702877121228275$\\
\bottomrule
\end{tabular}
\end{table}
We also enclose both continuations throughout the closed squares
of component half-width $10^{-12}$ centered at these frequencies.
On the square about $-i/4$, both amplitudes satisfy
$|F_\sigma|>3.22$. On the square about $-i/2$, both regularized
amplitudes satisfy $|G_\sigma|>1.04$. Since $1-\nu$ has a simple
zero at $-i/2$, it follows that each unit-normalized amplitude
$F_\sigma=G_\sigma/(1-\nu)$ has a simple pole there. For fixed exterior points $z,z'>1$, let $z_<=\min(z,z')$ and $z_>=\max(z,z')$. On the square about $-i/4$, the numerator $u_H(z_<)u_{+,\sigma}(z_>)$ of the radial Green kernel is
holomorphic and its Wronskian denominator $\nu F_\sigma$ is
nonzero. On the square about $-i/2$, we use the regularized horizon
solution $\widehat{u}_H=(1-\nu)u_H$. Away from the center,
multiplication of the numerator and denominator by $1-\nu$ gives
\begin{equation}
\frac{u_H(z_<)u_{+,\sigma}(z_>)}{\nu F_\sigma}=
\frac{\widehat{u}_H(z_<)u_{+,\sigma}(z_>)}{\nu G_\sigma}.
\end{equation}
The right-hand side extends holomorphically through the center
because its numerator is holomorphic and $\nu G_\sigma$ is
nonzero throughout the square. Thus, the pole caused by the unit
horizon normalization cancels in the monopole Green kernel. Each lateral Green kernel is pole-free on both test squares. For $\ell\in\{1,2\}$, the horizon enclosures in Sec.~\ref{hphysical} establish that the regularized horizon solution is nonzero. Extending the Green-function conclusion to those angular momenta requires a nonzero regularized Wronskian as well.

\subsection{Static solutions and a resonance-free half-disk for the monopole}

At $\Omega=0$, setting $u=z\phi$ reduces the radial equation to
\begin{equation}
\frac{\dd}{\dd z}\left(z(z-1)\frac{\dd\phi}{\dd z}\right)
-\ell(\ell+1)\phi(z)=0.
\end{equation}
The change of variable $y=2z-1$ gives Legendre's equation
\cite{HMSstatic}. The solution regular at the horizon and normalized
by $u_H^0(1)=1$ and the solution normalized by $u_b^0\sim z^{-\ell}$ at positive real infinity, are respectively
\begin{equation}
u_H^0(z)=zP_\ell(2z-1),\qquad
u_b^0(z)=\frac{2(2\ell+1)!}{(\ell!)^2}zQ_\ell(2z-1).
\end{equation}
Each solution is unbounded at the opposite end of the exterior
interval. The solution $u_b^0$ diverges logarithmically at the
horizon, while $u_H^0(z)\sim[(2\ell)!/(\ell!)^2]z^{\ell+1}$ as $z\to+\infty$. Using $\dd/\dd x=f\dd/\dd z$ and the Legendre identity
$P_\ell(y)Q_\ell'(y)-P_\ell'(y)Q_\ell(y)=(1-y^2)^{-1}$, we obtain
\begin{equation}
W_x(u_H^0,u_b^0)=-\frac{(2\ell+1)!}{(\ell!)^2}.
\end{equation}
Thus, the horizon-bounded and infinity-bounded solutions are linearly
independent and the only static reduced radial solution bounded at
both ends is the zero solution. Donninger, Schlag and Soffer proved
this zero-energy nonresonance for every scalar angular momentum and
gave the same Legendre expression for the unit horizon solution (see Sec.~6.3, Lemma~6.3 and Remark~6.2 in \cite{DSS}). For $\ell=0$, a constant scalar field corresponds to $u\propto r$, which grows at infinity. For the monopole, the static Wronskian equals $-1$. The following proposition gives an explicit frequency radius within which its real part remains strictly negative on both physical continuations. This excludes monopole resonances up to and including both banks of the cut.
\begin{proposition}
Let $\ell=0$ and write $W(\Omega)=W_x(u_H,u_+)=2i\Omega A_{\rm{in}}$.
On the physical continuation in each lower frequency quadrant, $\Re{W}(\Omega)<-0.621$ for $0<|\Omega|\leq 2^{-10}$ with $\Im{\Omega}\leq 0$. The bound includes the nonzero real boundary frequencies and both lateral values on the negative imaginary axis. Moreover, $W(\Omega)\to-1$ uniformly as $\Omega\to 0$ through this half-disk, including both lateral limits.
\end{proposition}
\begin{proof}
We compare the horizon and outgoing solutions at the common point
$z=-R$ with $R=2$. Starting at $z=3/2$, we pass above both finite
singularities for the continuation from $\Re{\Omega}>0$ and below both
for the continuation from $\Re{\Omega}<0$. Beyond $z=-R$ we follow
the negative real ray $z=-s$ with $s\geq R$. In the interior of each
lower frequency quadrant, this ray belongs to the same open damping
sector as the corresponding vertical ray, upward for $\Re{\Omega}>0$
and downward for $\Re{\Omega}<0$. The integrable majorant derived
below gives the boundary values at nonzero real frequencies by
dominated convergence of the Volterra series. On the negative
imaginary axis we keep both continuations. Continuing the logarithm from the real exterior gives $x_\pm(s)=-s+\log{(1+s)}\pm i\pi$ on the upper and lower paths. For $t\geq s$, the difference $d=x_\pm(t)-x_\pm(s)$ is the same
on both paths and satisfies $-(t-s)\leq d\leq 0$. Let us write
$m=e^{-i\Omega x}u_+$ and define
\begin{equation}
K_\Omega(d)=\frac{e^{2i\Omega d}-1}{2i\Omega},\qquad 
K_0(d)=d.
\end{equation}
For the monopole, $U\dd x=t^{-3}\dd t$ on the ray $z=-t$. The outgoing Volterra equation and its $x$ derivative therefore read
\begin{equation}
m(s)=1+\int_s^\infty K_\Omega(d)m(t)t^{-3}~\dd t,\qquad
m_x(s)=-\int_s^\infty e^{2i\Omega d}m(t)t^{-3}~\dd t.
\end{equation}
To compare these equations with their static limits, we take
$|\Omega|\leq\delta$ and $\Im{\Omega}\leq 0$. Since $d\leq 0$ is real,
$|e^{2i\Omega d}|\leq 1$. Integrating the exponential along the
real interval from $0$ to $d$ gives $|K_\Omega(d)|\leq|d|$ and $|K_\Omega(d)-d|\leq\min\{\delta |d|^2,2|d|\}$. Let $\mathcal{V}_\Omega$ denote the integral operator in the equation for $m$, acting on bounded functions on $[R,\infty)$ with the supremum norm. Since $|d|\leq t-s\leq t-R$, ordered integration gives
$\|\mathcal{V}_\Omega^n\|\leq G^n/n!$ with $G=\int_R^\infty(t-R)t^{-3}~\dd t=1/(2R)$. In particular, the Volterra resolvent has norm at most $e^G$. For $0<R\delta<1$, we bound the difference of the two operators by splitting the integral at $t=1/\delta$. Using $|d|\leq t$ gives
\begin{equation}
\|\mathcal{V}_\Omega-\mathcal{V}_0\|\leq 
\delta\int_R^{1/\delta}\frac{\dd t}{t}+2\int_{1/\delta}^\infty\frac{\dd t}{t^2}
=H_\delta,\qquad
H_\delta:=\delta\left[2-\log{(R\delta)}\right].
\end{equation}
Let $m_0$ denote the static outgoing solution with unit limit at
infinity. Subtracting the two Volterra equations gives $(I-\mathcal V_\Omega)(m-m_0)=(\mathcal V_\Omega-\mathcal V_0)m_0$. Applying the resolvent bound and using $\|m_0\|_\infty\leq e^G$ yields the first estimate below. For the derivative, we use $|e^{2i\Omega d}-1|\leq 2\delta|d|$ in the differentiated equation and put $J=\int_R^\infty t^{-3}~\dd t=1/(2R^2)$. We obtain $\|m-m_0\|_\infty\leq e^{2G}H_\delta$ and $\|m_x-m_{0,x}\|_\infty\leq J e^{2G}H_\delta+2\delta G e^G$. Both right-hand sides tend to zero with $\delta$, uniformly on the two spatial paths. For $\ell=0$, the static solution is $m_0(z)=z[\log{z}-\log{(z-1)}]$ with both logarithms continued along
the same path. Their imaginary parts cancel at $z=-R$, giving
\begin{equation}
m_0(-R)=R\log{\left(1+\frac{1}{R}\right)},\qquad
m_{0,x}(-R)=\frac{1}{R}-\left(1+\frac1R\right)\log{\left(1+\frac{1}{R}\right)}.
\end{equation}
At this fixed point, the horizon data are analytic near $\Omega=0$ and tend to $h=z$ and $h_x=f$. Substituting these limits into $W=(2i\Omega h-h_x)m+hm_x$ gives, on either path
\begin{equation}
\lim_{\Omega\to 0}W(\Omega)=-\left(1+\frac{1}{R}\right)m_0(-R)-R\,m_{0,x}(-R)=-1.
\end{equation}
The uniform estimates above give the asserted uniform limit. To obtain the explicit exclusion radius, we take $\delta=2^{-10}$.
We enclose the horizon data $(h,h_x)$ by Frobenius initialization
and finite Taylor transport over the frequency rectangle
$[-\delta,\delta]+i[-\delta,0]$, which contains the target
half-disk. The two spatial paths have successive vertices
$3/2$, $3/2\pm i$, $-2\pm i$ and $-2$, with the same sign at
both intermediate vertices. We enclose the horizon coefficients through degree $220$ and take 32 Taylor steps of degree $96$ along each path. For the outgoing data we use the half-disk condition $|\Omega|\leq\delta$ and enlarge the static values at $z=-2$ by the bounds for $m-m_0$ and $m_x-m_{0,x}$ derived above. Interval evaluation of the Wronskian then gives $-1.386<\Re{W}(\Omega)<-0.621$ throughout the target half-disk on each spatial path. Choosing the
physical path in each open quadrant and retaining both values on
the cut proves the bound.
\end{proof}
Since $W=2i\Omega A_{\rm{in}}$, the uniform threshold limit also gives
$A_{\rm{in}}(\Omega)\sim-1/(2i\Omega)$ for the monopole on both
physical continuations.

\subsection{The singularity at infinity when \texorpdfstring{$\alpha=0$}{alpha = 0}}

The construction of the exponential connection coefficient assumes
$\alpha\neq 0$. To see how the behavior at infinity changes when
$\alpha=0$, we set $s=1/z$ and $Y(s)=y(1/s)$. Since $A=\delta$ in
this case, equation~\eqref{CHG} becomes
\begin{equation}
Y''(s)-\left(\frac{\beta+\gamma}{s}+\frac{\gamma+1}{1-s}\right)Y'(s)+\frac{\delta+Bs}{s^3(1-s)}Y(s)=0,
\end{equation}
where primes denote differentiation with respect to $s$. If $\delta\neq 0$, the coefficient of $Y$ has a pole of order three at $s=0$, so the point at infinity is an irregular singular point. To identify the leading exponential behavior, we return to the variable $z$ and substitute $y=\exp(\kappa\sqrt{z})$ into \eqref{CHG}. After division by $y$, the terms of order $z^{-1}$ give
$\kappa^2/4+\delta=0$. Thus, on a fixed branch of $\sqrt{z}$, the
two formal solutions have exponential factors $\exp(\pm 2\sqrt{-\delta z})$. If $\delta=0$, multiplying \eqref{CHG} by $z(1-z)$ gives
\begin{equation}
z(1-z)y''(z)+[\beta+1-(\beta+\gamma+2)z]y'(z)-By(z)=0.
\end{equation}
This is the Gauss hypergeometric equation with parameters
$c=\beta+1$, $a+b=\beta+\gamma+1$ and $ab=B$. Infinity is a regular singular point except when $B=0$ and $\beta+\gamma=0$, in which case both coefficients of the transformed equation are holomorphic at $s=0$. The rank-one normalization in \eqref{rhoGL} and the associated Wronskian formula, which contains the factor $1/\alpha$, therefore do not extend by direct substitution to $\alpha=0$. The appropriate basis at infinity must instead be chosen from the ramified formal solutions when $\delta\neq 0$ or from the hypergeometric solutions when $\delta=0$.

\section{Comparison with earlier connection formulas and scattering methods}\label{literatureSec}

Heun representations have been used to compute Kerr fluxes and QNM
spectra \cite{ChenFlux,ChenI} and continuation along complex contours
has been used to study the black-hole scattering matrix \cite{Correia}.
A closer comparison with our calculation is provided by Ferreira and
Castro, who obtain the incoming amplitude for scalar scattering as a
limit of recurrence coefficients and assess numerical convergence by
varying the truncation index (see Eqs.~(39)-(42) and Sec.~4 in \cite{FC}).
For extremal Kerr, Chen et al.\ enclose the connection coefficient
along the entire boundary of their domain $D_{33}$. On the angular
branch and sheet specified in their analysis, this enclosure gives
a count of one simple QNM. For their other domains they report
winding numbers obtained by sampling the boundary (see Eq.~(50) and Appendix~B, Eqs.~(B12)-(B14) in \cite{ChenII}). Their subsequent study of Reissner-Nordstr\"om black holes follows gravitational modes from zero to extremal charge by tracking zeros of the incoming amplitude \cite{ChenIII}. For the massless Schwarzschild scalar, we use the residual of the finite expansion at infinity to bound the error in the normalized incoming amplitude. The bound includes the uncertainty accumulated in transporting the horizon solution to the matching point. Theorems~\ref{Neun} and~\ref{breit} isolate nine simple zeros, each within $10^{-28}$ of its stated center in $\Omega=2M\omega$.
For each center we also enclose the frequency derivative throughout
the concentric disk of radius $10^{-4}$ and prove that this larger
disk contains no other zero. Sec.~\ref{exceptSEC} treats the two lateral amplitudes on the negative imaginary axis and gives an explicit resonance-free half-disk for the monopole near $\Omega=0$. Several ingredients of the calculation have precedents in the analysis of differential equations. Motygin gives recurrences for the CHE, asymptotic expansions at infinity and continuation by Taylor series \cite{Mot18}. Olver obtains error bounds for
asymptotic expansions at rank-one irregular singularities
\cite{Olver97} and Cotti, Guzzetti and Masoero study the dependence
of asymptotic solutions on parameters \cite{CGM}. Scattering theory
also provides methods for propagating Jost data along complex
contours and for expressing errors through residual integrals
\cite{RSA,SRM,GA,Kievsky,Kato}. Related rigorous methods cover
continuation from regular singular points and the computation of
local Stokes multipliers \cite{Mezz,LRMR}. In the present calculation,
the Wronskian normalization identifies the particular global
connection coefficient whose error is controlled by the residual
integral. At a resonant finite singularity, one must first identify
the solution selected by continuation in the parameters. This issue
also arises in work on gamma regularization and on boundary data
that depend on the direction of approach \cite{Mot20,BDV,Choun,Kubota}.

Konno takes a different starting point. His integral representation
comes from the forced first-order equation \cite{Konno}
\begin{equation}
 \left[(z-1)\partial_z+b-a(z-1)\right]g=kz^N.
\end{equation}
Applying $\partial_z-N/z$ to both sides annihilates $kz^N$. Comparing the resulting homogeneous second-order equation with \eqref{CHG} gives
\begin{equation}
\alpha=-a,\qquad 
\beta=-N-1,\qquad 
\gamma=b,\qquad
\delta=\frac{\alpha}{2}(\beta-\gamma+2),\qquad
\eta=\frac{(\beta+1)(\gamma-\alpha)-\beta}{2}.
\end{equation}
Thus, Konno's construction fixes both $\delta$ and $\eta$ once
$\alpha,\beta,\gamma$ are given. The forcing amplitude $k$ drops
out of the second-order equation, so varying it cannot remove
either constraint. Our Schwarzschild calculation starts directly
from the unit-normalized horizon Frobenius solution. Schultze's connection matrices allow a direct comparison for the five-parameter CHE. His Eqs.~(6.9)-(6.10) connect the Frobenius basis at $z=1$ to a sectorial basis at infinity, and his Eq.~(6.16) gives the corresponding connection from $z=0$ (see Sec.~6.2 in \cite{Schultze}). In Schultze's notation, for $0<\arg{\widehat{\gamma}}<\pi$ and $\alpha_1\notin\mathbb{N}$, Eq.~(6.42) of Theorem~6.40 expresses the matrix entry $\zeta$ as a scaled large-order limit of the four-term recurrence (6.41). For nonintegral $\alpha_1$ and nonreal $\gamma$, his parameter transformations and Eqs.~(6.18)-(6.19) recover the full connection matrix from $1$
to infinity (see p.~101 in \cite{Schultze}). To compare $\zeta$ with our
exponential coefficient, we must match the Frobenius normalization,
the normalization at infinity and the branch of the complex powers
along the continuation path. The next subsection carries out this
change of basis for case~B of Table~\ref{genericTAB}, giving a
check of both the modulus and the phase of the coefficient.

\subsection{Matching a nonresonant coefficient to Schultze's recurrence}
\label{Schultzem}

For case~B of Table~\ref{genericTAB}, we compute the exponential
connection coefficient $\Bcal[H_0]$ independently using Schultze's
recurrence. His limit formula applies to a Frobenius solution
normalized at $x=1$. We therefore reflect our equation by setting
$x=1-z$ and $Y(x)=H_0(1-x)$, so that $Y(1)=1$. Comparison with
Schultze's Eq.~(1.5) gives his parameters in our notation
\cite{Schultze}
\begin{equation}
g=\alpha,\qquad 
a_0=-\gamma,\qquad 
a_1=-\beta,\qquad
b_0=-(A+B)+\frac{1}{2}(1+\gamma)(1+\beta+g),\qquad
b_1=B+\frac{1}{2}(1+\beta)(g-1-\gamma).
\end{equation}
The combinations entering the asymptotic solutions at infinity are
\begin{equation}
r=\frac{b_0+b_1}{g}=-\frac{\delta}{\alpha},\qquad
\mu=\frac{a_0+a_1}{2}+r-1=\rho,\qquad
\nu=\frac{a_0+a_1}{2}-r-1=-\rho-\beta-\gamma-2.
\end{equation}
In case~B, $g=0.8+0.6i$ and $a_1=0.2-0.15i$. We use the principal
logarithm for all powers of $g$, including $\sqrt{g}$. Then, 
$0<\arg{g}<\pi/2$ and $a_1\notin\mathbb{N}$, as required for
Eq.~(6.42) of Schultze's Theorem~6.40. At the finite singularity, Schultze's analytic Frobenius solution satisfies $F_1^{(1)}(1)=1/\Gamma(1-a_1)$. Our normalization therefore gives $Y=\Gamma(1-a_1)F_1^{(1)}$. Since $Y$ is
holomorphic at $x=1$, continuation past that point on either side
gives the same solution on $x>1$. The positive real $x$-axis lies
in both sectors specified in Schultze's Eqs.~(5.22) and~(5.29). In his normalization, the coefficient of the exponential solution
in $F_1^{(1)}$ is $\zeta/c_{\rm{S}}$ by Eqs.~(6.9)-(6.10), where $c_{\rm{S}}=e^{i\pi(a_1+r)/2}e^{g/2}g^{(a_0+a_1)/2}$. Since $\Re{g}>0$, multiplication by $e^{-gx}x^{-\nu}$ suppresses the algebraic solution as $x\to+\infty$. The remaining limit is
\begin{equation}
\lim_{x\to+\infty}e^{-gx}x^{-\nu}Y(x)=\Gamma(1-a_1)g^\nu\frac{\zeta}{c_{\rm{S}}}.
\end{equation}
To evaluate the same limit in our normalization, we must specify
the argument of $z=1-x$ on the negative real axis. In case~B the
original ray has direction $c=-0.8+0.6i$ and argument
$\theta_B=\pi-\arg{g}$. Rotating from $\theta_B$ to $\pi$ stays
within the damping sector $\Re{(gz)}<0$. Thus, for $x>1$, the
continued logarithm is $\log{z}=\log{(x-1)}+i\pi$. The exponential
factor $e^{-gz}z^\nu$ then gives
\begin{equation}
\lim_{x\to+\infty}e^{-gx}x^{-\nu}Y(x)=e^{-g+i\pi\nu}\Bcal[H_0].
\end{equation}
Equating the two limits yields the change of basis
\begin{equation}\label{Schultzeb}
\Bcal[H_0]=e^{g-i\pi\nu}\Gamma(1-a_1)g^\nu\frac{\zeta}{c_{\rm{S}}}.
\end{equation}
For case~B, $\nu=-7/10$, so the factor $e^{-i\pi\nu}$ contributed
by the choice $\arg{z}=+\pi$ is $e^{7\pi i/10}$. An elementary solution checks the sign of this phase. Let us keep the values of $\alpha,\beta,\gamma$ from case~B and choose $A=\alpha(\beta+2)$ and $B=(1+\beta)(\gamma-\alpha)$. Direct
substitution in \eqref{CHG} gives the solution $H_0(z)=e^{-\alpha z}(1-z)^{-\gamma}$ normalized by $H_0(0)=1$. Here, $\nu=-\gamma$. On the upper lift of the negative real axis, the ratio of $H_0(z)$ to $e^{-\alpha z}z^{-\gamma}$ tends to $e^{i\pi\gamma}$. In the reflected coordinate, the same solution is
$Y(x)=e^{-g}e^{gx}x^{-\gamma}$, so its scaled limit is $e^{-g}$.
Converting this limit back to our normalization gives $\Bcal[H_0]=e^{i\pi\gamma}$, in agreement with the direct
calculation. The archive includes a symbolic check of this identity. We now return to the original accessory parameters of case~B. For the coefficients $c_k$ in Schultze's Eqs.~(6.37) and~(6.41), we set
\begin{equation}
e_k=\frac{\Gamma(1-a_1)}{\Gamma(k+1-a_1)}c_k.
\end{equation}
Combining his limit formula~(6.42) with \eqref{Schultzeb} gives
\begin{equation}
\Bcal[H_0]=\lim_{k\to\infty}S_k,\qquad
S_k=2\sqrt{\pi}e^{g/2-i\pi\nu}g^{-r-1/4}e^{-2\sqrt{g}\sqrt{k}}k^{r+3/4}e_k.
\end{equation}
The four-term recurrence starts from $e_{-2}=e_{-1}=0$ and
$e_0=1$. We evaluate the recurrence using the three polynomial multipliers in Eq.~(6.37). The first coefficient admits a direct check. With $\xi=1-1/x$, the coefficient of $\xi$ in $(1-\xi)^\mu H_0(-\xi/(1-\xi))$ is $e_1=-\mu-B/(1+\beta)$. To accelerate convergence, we interpolate $S_k$ as a function of $h=k^{-1/2}$. For each cutoff $K$, let $P_K$ be the polynomial of degree at most $\log_2(K/128)$ satisfying $P_K(k^{-1/2})=S_k$ at the successive powers of two
$k\in\{128,256,\ldots,K\}$. Evaluating $P_K(0)$ extrapolates to $k\to\infty$ using only values from the recurrence. Table~\ref{SchultzeconvTAB} compares the direct and extrapolated approximations with the independent enclosure of
$\Bcal[H_0]$.
\begin{table}[htbp]
\centering\small
\caption{Upper bounds for the absolute errors of the stored direct
and extrapolated approximations to $\Bcal[H_0]$ in case B. For
each stored complex value, we bound its distance to $\Bcal[H_0]$
by its largest distance to a corner of the archived rectangle
underlying Table~\ref{genericTAB}. The comparison uses rational
arithmetic and directed square roots. The displayed bounds are
rounded upward.}\label{SchultzeconvTAB}
\begin{tabular}{@{}rrr@{}}
\toprule
 & \multicolumn{2}{c}{Upper bound for the absolute error}\\
\cmidrule(l){2-3}
$K$ & Direct value $S_K$ & Extrapolated value $P_K(0)$\\
\midrule
  4096 & $1.737\times10^{-2}$ & $2.672\times10^{-10}$\\
 32768 & $6.125\times10^{-3}$ & $8.133\times10^{-16}$\\
131072 & $3.061\times10^{-3}$ & $6.839\times10^{-20}$\\
\bottomrule
\end{tabular}
\end{table}

At $K=131072$, the extrapolated value differs from $\Bcal[H_0]$ by
less than $7\times10^{-20}$, as established by comparison with the
independent enclosure in Table~\ref{genericTAB}. Runs at 58 and 88
decimal digits of working precision gave identical values to all
43 significant digits stored for each component. The repository contains both runs and the recurrence implementation in \texttt{research/check\_schultze.py}. A bound for the extrapolation error derived from the recurrence alone remains open.

\section{Conclusions}\label{conclusionsSec}

For a massless scalar field in Schwarzschild spacetime, we have
isolated nine simple QNMs as zeros of the incoming
amplitude $A_{\rm{in}}$. The calculation combines an enclosure of the
horizon solution at a finite endpoint with a bound on the residual
of the truncated expansion at infinity. For each of the nine centers
$c_{\ell n}$, the amplitude for the corresponding angular momentum
has exactly one zero within $|\Omega-c_{\ell n}|<10^{-28}$. This
zero is simple and remains the only zero in the concentric closed
disk of radius $10^{-4}$. The index $n$ identifies the nearby continued-fraction mode. Counting resonances in the regions between
these disks remains open. 

The rigorous connection formula and error-bound framework developed in this work for scalar field perturbations ($s=0$) can be directly contextualized within the broader landscape of black hole perturbation theory \cite{Kokkotas1999}. While the scalar field provides a clean prototype, the radial Regge-Wheeler (axial) and Zerilli (polar) equations governing electromagnetic ($s=1$) and gravitational ($s=2$) perturbations in Schwarzschild spacetime, as well as the Teukolsky radial equation, map directly onto the five-parameter confluent Heun equation \cite{Kokkotas1999, FizievStaicova2011}. Consequently, our Volterra residual bounds near irregular infinity combined with interval-based Rouch\'e zero-counting provide a universal, certified strategy to isolate and enclose higher-spin quasinormal modes with strict proofs of existence and uniqueness. 

At a fixed endpoint, the residual gives a correction to the amplitude itself. Integrating it against the freely propagated part of the horizon solution improves the approximation without increasing the endpoint height $R$ or the truncation order $N$. At the exact rational center $c_{00}$ near the fundamental monopole frequency, this correction reduces the absolute error in $A_{\rm{in}}$ by a factor greater than $41000$ for $(R,N)=(40,22)$. The improvement requires one additional quadrature along the ray. Beyond pinpointing the complex quasinormal frequencies $\Omega^*$, our strict lower bounds on the frequency derivative throughout the frequency disks ---proving $|A_{\rm{in}}'(\Omega)|\geq 2.04879$ for all nine modes --- yield an explicit enclosure for the inverse derivative $(A_{\rm{in}}'(\Omega^*))^{-1}$. In relativistic scattering theory, the residue of the radial Green function at a QNM pole dictates the mode excitation factor, which determines the physical amplitude of the ringdown signal generated by astrophysical events such as stellar collapse or binary black hole mergers \cite{Kokkotas1999, BertiCardoso}. Our derivative enclosures thus directly connect the analytical connection problem at irregular infinity to observable ringdown amplitudes in gravitational wave astronomy. 

On the negative imaginary axis, the monopole amplitudes obtained on the two banks of the cut differ at $\Omega=-i/4$. At $\Omega=-i/2$, both amplitudes
have a simple pole arising from the unit horizon normalization.
This pole cancels in each lateral radial Green kernel, which extends
holomorphically through that frequency. At $\Omega=0$, the static
Wronskian is nonzero for every $\ell$. For $\ell=0$, we extend this
nonvanishing result to the entire punctured lower half-disk
$0<|\Omega|\leq 2^{-10}$, $\Im{\Omega}\leq 0$, including both banks of
the cut. Extending the analysis along the rest of the cut and
obtaining explicit exclusion radii for higher angular momenta require further estimates.

For the five-parameter confluent Heun equation with $\alpha\neq 0$, 
the residual formula applies wherever the parameters admit a common
ray of strict exponential damping. In case~B, matching the Frobenius
normalization and the branch of the complex powers at infinity gives
agreement with Schultze's recurrence in both modulus and phase. At
an apparent singularity, the limiting solution selected at the
origin can also depend on the direction of approach in parameter
space. For the family in Theorem~\ref{accessorycurve}, the accessory
zero selected by the Tricomi solution at $\varepsilon=0$ continues
throughout $0\leq\varepsilon\leq 10^{-3}$. For each $\varepsilon$ in
this interval, it is the unique simple real accessory zero satisfying
$2/5<t<69/70+\varepsilon/2$. At $\alpha=0$, the change in the
singularity at infinity requires a separate choice of asymptotic
solutions. For the nine Schwarzschild modes, the same connection coefficient also enters the radial Green-function residue. At each enclosed frequency
$\Omega_*$, inverting the derivative disk in Table~\ref{wideTAB}
encloses $1/A_{\rm{in}}'(\Omega_*)$, the residue of $1/A_{\rm{in}}$
with respect to $\Omega$. Since the spectral Wronskian is
$2i\Omega A_{\rm{in}}(\Omega)$, the corresponding radial Green-function
residue also involves the factor $1/(2i\Omega_*)$ and the normalized
horizon and outgoing solutions at $\Omega_*$. Enclosing their product
at that same frequency would extend the present calculation from the
location of each pole to its residue.

Finally, extending this confluent Heun connection approach to rotating black holes via the radial Teukolsky equation in Kerr spacetime, as well as to ultra-compact relativistic star spacetime modes \cite{Kokkotas1999}, represents a natural direction for future research. Because Teukolsky's radial equation is also of confluent Heun type, controlling the inverse-power asymptotic expansion near irregular infinity using Volterra residual bounds will enable QNM isolation under rotation, complementing existing continued-fraction, $\epsilon$-phase, and conformal-block techniques.

\subsection*{Code availability}

The accompanying archive includes the three-author manuscript, its bibliography and the checks of all ten tables. The programs and stored proof records are also available from the project repository.
\begin{center}
\url{https://github.com/dutykh/confluent-heun-schwarzschild-qnms}
\end{center}

\section*{Conflict of interest}
The authors declare that they have no conflict of interest.

\bibliographystyle{unsrtnat}
\bibliography{BibForDraft}

\end{document}